\def\paperstyle{arxiv}
\def\paperedition{journal}
\def\bluechanges{0}
\def\linenumbersbuild{0}
\def\showdraftbuild{0}
\def\anonymousbuild{0}
\def\finalbuild{1}
\providecommand{\paperstyle}{lipics}
\providecommand{\bluechanges}{1}
\providecommand{\showdraftbuild}{0}
\providecommand{\anonymousbuild}{1}
\providecommand{\finalbuild}{0}
\ifnum\finalbuild=1\relax
  \def\bluechanges{0}
  \def\showdraftbuild{0}
\fi
\makeatletter
\def\input@path{{styles/lipics/}{styles/lncs/}{styles/siam/}{styles/arxiv/}}
\makeatother
\RequirePackage{etoolbox}
\ifnum\finalbuild=1\relax
  \ifdefstring{\paperstyle}{lipics}{}{\def\linenumbersbuild{0}}
\fi

\ifdefstring{\paperstyle}{arxiv}
  {\providecommand{\paperedition}{journal}}
  {\providecommand{\paperedition}{conference}}
\ifdefstring{\paperstyle}{lipics}
  {\providecommand{\linenumbersbuild}{1}}
  {\providecommand{\linenumbersbuild}{0}}
\PassOptionsToPackage{ruled}{algorithm}
\ifdefstring{\paperstyle}{lipics}{%
  \PassOptionsToClass{cleveref,autoref,thm-restate}{lipics-v2021}%
  \ifnum\anonymousbuild=1\relax
    \documentclass[a4paper,anonymous,USenglish]{lipics-v2021}%
  \else
    \documentclass[a4paper,UKenglish]{lipics-v2021}%
  \fi
}{%
  \ifdefstring{\paperstyle}{lncs}{\documentclass[runningheads,envcountsame]{llncs}}{%
    \ifdefstring{\paperstyle}{siam}{\documentclass[twoside,leqno]{article}}{%
      \ifdefstring{\paperstyle}{arxiv}{\documentclass[11pt,a4paper]{article}}{%
        \errmessage{Unknown paperstyle: choose arxiv, lipics, lncs, or siam}}}}}

\usepackage{float}
\usepackage{xcolor}
\definecolor{ioOrange}{HTML}{E69F00}
\definecolor{ioSkyBlue}{HTML}{56B4E9}
\definecolor{ioBluishGreen}{HTML}{009E73}
\definecolor{ioYellow}{HTML}{F0E442}
\definecolor{ioBlue}{HTML}{0072B2}
\definecolor{ioVermillion}{HTML}{D55E00}
\definecolor{ioReddishPurple}{HTML}{CC79A7}
\definecolor{ioBlack}{HTML}{000000}

\colorlet{oiOrange}{ioOrange}
\colorlet{oiSkyBlue}{ioSkyBlue}
\colorlet{oiBluishGreen}{ioBluishGreen}
\colorlet{oiYellow}{ioYellow}
\colorlet{oiBlue}{ioBlue}
\colorlet{oiVermillion}{ioVermillion}
\colorlet{oiReddishPurple}{ioReddishPurple}
\colorlet{oiBlack}{ioBlack}

\usepackage{styles/arxiv/custom-arxiv}
\theoremstyle{definition}
\arxivsharedtheorem{exercise}{Exercise}
\arxivsharedtheorem{solution}{Solution}
\arxivsharedtheorem{property}{Property}
\theoremstyle{remark}
\arxivsharedtheorem{note}{Note}

\usepackage{orcidlink}
\newcommand{\PaperORCID}[1]{%
  {\colorlet{orcidlogocol}{ioReddishPurple}\,\orcidlink{#1}}%
}

\PassOptionsToPackage{section}{placeins}
\usepackage{multirow}
\usepackage{dsfont}
\usepackage{mathrsfs}
\usepackage{mathtools}
\usepackage{url}
\usepackage{xspace}
\usepackage[most]{tcolorbox}
\usepackage{microtype}
\usepackage{graphicx}
\usepackage{xcolor}
\usepackage{booktabs}
\usepackage{tabularx}
\usepackage{tikz}
\usetikzlibrary{decorations.pathreplacing}
\usepackage{standalone}
\usepackage[ruled]{algorithm}
\usepackage{algpseudocode}
\ifnum\finalbuild=1\relax
  \usepackage[disable]{todonotes}
\else
  \usepackage[textsize=small]{todonotes}
\fi
\usepackage{thmtools}
\usepackage{thm-restate}
\usepackage{placeins}
\usepackage{changepage}
\usepackage{doi}
\newcommand{\lt}{\ensuremath{L}}
\newcommand{\deftg}{\ensuremath{\mathcal{G}=(G_1, \ldots, G_{\lt})}}
\newcommand{\tg}{\ensuremath{\mathcal{G}}}

\newcommand{\WTA}{\textnormal{\textsc{WTA}}}
\newcommand{\RBSC}{\textnormal{\textsc{RBSC}}}
\newcommand{\OPT}{\operatorname{OPT}}
\newcommand{\tw}{\operatorname{tw}}

\newcommand{\PaperStatementReference}[3]{%
  \crefname{#1}{#2}{#3}%
  \Crefname{#1}{#2}{#3}%
  \ifdefstring{\paperstyle}{arxiv}{}{%
    \AtBeginEnvironment{#1}{\crefalias{theorem}{#1}}%
  }%
}
\PaperStatementReference{theorem}{Theorem}{Theorems}
\PaperStatementReference{definition}{Definition}{Definitions}
\PaperStatementReference{lemma}{Lemma}{Lemmas}
\PaperStatementReference{corollary}{Corollary}{Corollaries}
\PaperStatementReference{proposition}{Proposition}{Propositions}
\PaperStatementReference{claim}{Claim}{Claims}
\PaperStatementReference{observation}{Observation}{Observations}
\PaperStatementReference{remark}{Remark}{Remarks}
\PaperStatementReference{example}{Example}{Examples}
\PaperStatementReference{conjecture}{Conjecture}{Conjectures}
\PaperStatementReference{exercise}{Exercise}{Exercises}
\PaperStatementReference{note}{Note}{Notes}
\PaperStatementReference{assumption}{Assumption}{Assumptions}
\PaperStatementReference{prop_def}{Proposition-Definition}{Proposition-Definitions}
\PaperStatementReference{problem}{Problem}{Problems}
\PaperStatementReference{algo}{Algorithm}{Algorithms}
\PaperStatementReference{solution}{Solution}{Solutions}
\PaperStatementReference{property}{Property}{Properties}
\PaperStatementReference{question}{Question}{Questions}

\AddToHook{cmd/appendix/after}{%
}

\Crefname{figure}{Figure}{Figures}
\Crefname{claim}{Claim}{Claims}
\Crefname{algorithm}{Algorithm}{Algorithms}

\newif\ifSHOWDRAFT
\SHOWDRAFTfalse
\ifnum\showdraftbuild=1\relax\SHOWDRAFTtrue\fi

\allowdisplaybreaks

\NewCommandCopy{\standardoperatorname}{\operatorname}
\RenewDocumentCommand{\operatorname}{s m}{%
  \IfBooleanTF{#1}
    {\standardoperatorname*{\mathsf{#2}}}
    {\standardoperatorname{\mathsf{#2}}}%
}

\providecommand{\email}[1]{\href{mailto:#1}{#1}}

\newif\ifjournaledition
\ifdefstring{\paperedition}{journal}{\journaleditiontrue}{%
  \ifdefstring{\paperedition}{conference}{\journaleditionfalse}{%
    \PackageError{paper-template}{Unknown edition: \paperedition}{Use journal or conference.}}}
\newcommand{\journal}[1]{\ifjournaledition#1\fi}
\newcommand{\conference}[1]{\ifjournaledition\else#1\fi}
\newcommand{\new}[1]{{\ifnum\bluechanges=1\relax\color{ioBlue}\fi#1}}
\usepackage{array,enumitem,adjustbox}
\setlist{nosep}
\usetikzlibrary{arrows.meta,positioning}
\newcommand{\wtaFigureScale}{\ifjournaledition 1.028\else 1\fi}
\tikzset{
  wta figure/.style={scale=\wtaFigureScale,transform shape,font=\scriptsize,
    every label/.style={font=\scriptsize,inner sep=1pt}},
  wta vertex/.style={circle,draw=black,fill=white,minimum size=2.7mm,inner sep=0pt},
  wta waiting/.style={wta vertex,draw=ioOrange!80!black,fill=ioOrange!20},
  wta red element/.style={wta vertex,draw=ioVermillion,fill=ioVermillion!20},
  wta blue element/.style={wta vertex,draw=ioBlue,fill=ioSkyBlue!30},
  wta target/.style={wta vertex,draw=ioReddishPurple,fill=ioReddishPurple!20},
  wta private/.style={wta vertex},
  wta source/.style={wta vertex,draw=ioBluishGreen,fill=ioBluishGreen!20},
  wta redundant/.style={wta vertex,fill=gray!33},
  wta edge/.style={draw=gray,thin},
  wta unused wait/.style={wta edge,dashed},
  wta move/.style={draw=black,thick},
  wta wait/.style={wta move,dashed},
  wta gadget box/.style={draw=gray!50,thin,rounded corners=2pt},
  wta selected gadget/.style={draw=black,thick,rounded corners=2pt},
  wta selected set/.style={wta selected gadget,inner sep=3pt},
  wta time label/.style={midway,above=1pt,font=\tiny,text=black,inner sep=0pt},
  wta edge times/.style={midway,fill=white,inner sep=1pt,font=\tiny,text=black}
}

\title{Buying Time in Temporal Graphs}
\newcommand{\papershorttitle}{Buying Time in Temporal Graphs}
\newcommand{\paperkeywords}{temporal graphs, waiting time, parameterized complexity, approximation algorithms}
\date{11 October 2026}

\ifdefstring{\paperstyle}{lipics}{%
  \titlerunning{\papershorttitle}
  \hideLIPIcs % Remove for final publication and use editor-supplied event data.
}{}
\ifdefstring{\paperstyle}{lncs}{\titlerunning{\papershorttitle}}{}

\ExplSyntaxOn
\seq_new:N \g__paper_authors_seq
\seq_new:N \g__paper_institutions_seq
\tl_new:N \g__paper_names_tl
\tl_new:N \g__paper_running_tl
\tl_new:N \g__paper_author_list_tl
\tl_new:N \g__paper_institute_list_tl
\tl_new:N \l__paper_name_tl
\tl_new:N \l__paper_running_tl
\clist_new:N \l__paper_affiliations_clist
\tl_new:N \l__paper_email_tl
\tl_new:N \l__paper_orcid_tl
\tl_new:N \l__paper_homepage_tl
\tl_new:N \l__paper_funding_tl
\tl_new:N \l__paper_details_tl
\tl_new:N \l__paper_ids_tl
\tl_new:N \l__paper_institution_tl
\tl_new:N \l__paper_emails_tl
\seq_new:N \l__paper_emails_seq
\bool_new:N \g__paper_rendered_bool
\msg_new:nnn {paper-authors}{required}{Each~author~needs~a~name~and~at~least~one~affiliation.}
\msg_new:nnn {paper-authors}{empty}{Declare~at~least~one~author~in~authors.tex.}
\msg_new:nnn {paper-authors}{rendered}{Declare~authors~before~rendering,~and~render~only~once.}
\keys_define:nn {paper/author}
  {
    name .tl_set:N = \l__paper_name_tl,
    running-name .tl_set:N = \l__paper_running_tl,
    running_name .meta:n = {running-name={#1}},
    affiliation .code:n = {\clist_set:Nn \l__paper_affiliations_clist {{#1}}},
    affiliations .clist_set:N = \l__paper_affiliations_clist,
    email .tl_set:N = \l__paper_email_tl,
    orcid .tl_set:N = \l__paper_orcid_tl,
    homepage .tl_set:N = \l__paper_homepage_tl,
    funding .tl_set:N = \l__paper_funding_tl,
  }
\NewDocumentCommand \PaperAuthor {m}
  {
    \bool_if:NT \g__paper_rendered_bool {\msg_error:nn {paper-authors}{rendered}}
    \group_begin:
    \tl_clear:N \l__paper_name_tl
    \tl_clear:N \l__paper_running_tl
    \clist_clear:N \l__paper_affiliations_clist
    \tl_clear:N \l__paper_email_tl
    \tl_clear:N \l__paper_orcid_tl
    \tl_clear:N \l__paper_homepage_tl
    \tl_clear:N \l__paper_funding_tl
    \keys_set:nn {paper/author}{#1}
    \bool_lazy_or:nnTF
      {\tl_if_blank_p:V \l__paper_name_tl}
      {\clist_if_empty_p:N \l__paper_affiliations_clist}
      {\msg_error:nn {paper-authors}{required}}
      {
        \seq_gput_right:Nx \g__paper_authors_seq
          {
            {\exp_not:V \l__paper_name_tl}
            {\exp_not:V \l__paper_running_tl}
            {\exp_not:V \l__paper_affiliations_clist}
            {\exp_not:V \l__paper_email_tl}
            {\exp_not:V \l__paper_orcid_tl}
            {\exp_not:V \l__paper_homepage_tl}
            {\exp_not:V \l__paper_funding_tl}
          }
        \tl_if_empty:NF \g__paper_names_tl
          {
            \tl_gput_right:Nn \g__paper_names_tl {,~}
            \tl_gput_right:Nn \g__paper_running_tl {,~}
          }
        \tl_gput_right:NV \g__paper_names_tl \l__paper_name_tl
        \tl_if_blank:VTF \l__paper_running_tl
          {\tl_gput_right:NV \g__paper_running_tl \l__paper_name_tl}
          {\tl_gput_right:NV \g__paper_running_tl \l__paper_running_tl}
        \clist_map_inline:Nn \l__paper_affiliations_clist
          {
            \seq_if_in:NnF \g__paper_institutions_seq {##1}
              {\seq_gput_right:Nn \g__paper_institutions_seq {##1}}
          }
      }
    \group_end:
  }
\cs_new_protected:Npn \__paper_detail:n #1
  {
    \tl_if_empty:NF \l__paper_details_tl {\tl_put_right:Nn \l__paper_details_tl {;~}}
    \tl_put_right:Nn \l__paper_details_tl {#1}
  }
\cs_new_protected:Npn \__paper_author_separator:
  {\tl_if_empty:NF \g__paper_author_list_tl {\tl_gput_right:Nn \g__paper_author_list_tl {~\and~}}}
\cs_new_protected:Npn \__paper_render_article:nnnnnnn #1#2#3#4#5#6#7
  {
    \tl_clear:N \l__paper_details_tl
    \clist_map_inline:nn {#3}{\__paper_detail:n {##1}}
    \tl_if_blank:nF {#4}{\__paper_detail:n {\email{#4}}}
    \tl_if_blank:nF {#6}{\__paper_detail:n {\url{#6}}}
    \tl_if_blank:nF {#7}{\__paper_detail:n {#7}}
    \__paper_author_separator:
    \tl_gput_right:Nn \g__paper_author_list_tl {#1}
    \tl_gput_right:Nx \g__paper_author_list_tl
      {\exp_not:N \thanks{\exp_not:V \l__paper_details_tl}}
  }
\seq_new:N \g__paper_arxiv_notes_seq
\seq_new:N \g__paper_arxiv_seen_seq
\tl_new:N \l__paper_primary_tl
\tl_new:N \l__paper_author_notes_tl
\cs_new_protected:Npn \__paper_arxiv_collect:nnnnnnn #1#2#3#4#5#6#7
  {
    \exp_args:NnV \clist_if_in:nnT {#3}\l__paper_institution_tl
      {
        \tl_if_blank:nF {#4}
          {
            \seq_if_in:NnF \l__paper_emails_seq {#4}
              {
                \seq_put_right:Nn \l__paper_emails_seq {#4}
                \tl_if_empty:NF \l__paper_emails_tl
                  {\tl_put_right:Nn \l__paper_emails_tl {,~}}
                \tl_put_right:Nn \l__paper_emails_tl {\email{#4}}
              }
          }
        \clist_set:Nn \l__paper_affiliations_clist {#3}
        \tl_set:Nx \l__paper_primary_tl
          {\clist_item:Nn \l__paper_affiliations_clist {1}}
        \tl_if_eq:NNT \l__paper_primary_tl \l__paper_institution_tl
          {
            \tl_if_blank:nF {#6}
              {\tl_put_right:Nn \l__paper_author_notes_tl {~#1:~\url{#6}.}}
            \tl_if_blank:nF {#7}
              {\tl_put_right:Nn \l__paper_author_notes_tl {~#1:~#7}}
          }
      }
  }
\cs_new_protected:Npn \__paper_arxiv_notes:
  {
    \seq_map_inline:Nn \g__paper_institutions_seq
      {
        \tl_set:Nn \l__paper_institution_tl {##1}
        \tl_clear:N \l__paper_emails_tl
        \seq_clear:N \l__paper_emails_seq
        \tl_clear:N \l__paper_author_notes_tl
        \seq_map_inline:Nn \g__paper_authors_seq
          {\__paper_arxiv_collect:nnnnnnn ####1}
        \tl_set:Nn \l__paper_details_tl {##1}
        \tl_if_empty:NF \l__paper_emails_tl
          {
            \tl_put_right:Nx \l__paper_details_tl
              {~(\exp_not:V \l__paper_emails_tl)}
          }
        \tl_put_right:Nn \l__paper_details_tl {.}
        \tl_put_right:NV \l__paper_details_tl \l__paper_author_notes_tl
        \seq_gput_right:NV \g__paper_arxiv_notes_seq \l__paper_details_tl
      }
  }
\cs_new_protected:Npn \__paper_render_arxiv:nnnnnnn #1#2#3#4#5#6#7
  {
    \__paper_author_separator:
    \tl_gput_right:Nn \g__paper_author_list_tl {#1}
    \tl_if_blank:nF {#5}
      {\tl_gput_right:Nn \g__paper_author_list_tl {\PaperORCID{#5}}}
    \bool_set_false:N \l_tmpa_bool
    \clist_map_inline:nn {#3}
      {
        \bool_if:NT \l_tmpa_bool
          {\tl_gput_right:Nn \g__paper_author_list_tl {\textsuperscript{,}}}
        \bool_set_true:N \l_tmpa_bool
        \seq_if_in:NnTF \g__paper_arxiv_seen_seq {##1}
          {
            \seq_map_indexed_inline:Nn \g__paper_institutions_seq
              {
                \tl_if_eq:nnT {##1}{####2}
                  {\tl_gput_right:Nn \g__paper_author_list_tl {\footnotemark[####1]}}
              }
          }
          {
            \seq_gput_right:Nn \g__paper_arxiv_seen_seq {##1}
            \seq_map_indexed_inline:Nn \g__paper_institutions_seq
              {
                \tl_if_eq:nnT {##1}{####2}
                  {
                    \tl_gput_right:Nx \g__paper_author_list_tl
                      {\exp_not:N \thanks
                        {\seq_item:Nn \g__paper_arxiv_notes_seq {####1}}}
                  }
              }
          }
      }
  }
\cs_new_protected:Npn \__paper_render_lipics:nnnnnnn #1#2#3#4#5#6#7
  {
    \tl_clear:N \l__paper_details_tl
    \clist_map_inline:nn {#3}
      {
        \tl_if_empty:NF \l__paper_details_tl {\tl_put_right:Nn \l__paper_details_tl {~\and~}}
        \tl_put_right:Nn \l__paper_details_tl {##1}
      }
    \tl_if_blank:nF {#6}{\tl_put_right:Nn \l__paper_details_tl {~\and~\url{#6}}}
    \use:x
      {
        \exp_not:N \author {\exp_not:n {#1}}{\exp_not:V \l__paper_details_tl}
          {\exp_not:n {#4}}{\exp_not:n {#5}}{\exp_not:n {#7}}
      }
  }
\cs_new_protected:Npn \__paper_render_lncs:nnnnnnn #1#2#3#4#5#6#7
  {
    \tl_clear:N \l__paper_ids_tl
    \seq_map_indexed_inline:Nn \g__paper_institutions_seq
      {
        \clist_if_in:nnT {#3}{##2}
          {
            \tl_if_empty:NF \l__paper_ids_tl {\tl_put_right:Nn \l__paper_ids_tl {,}}
            \tl_put_right:Nn \l__paper_ids_tl {##1}
          }
      }
    \__paper_author_separator:
    \tl_gput_right:Nx \g__paper_author_list_tl
      {\exp_not:n {#1\inst}{\exp_not:V \l__paper_ids_tl}}
    \tl_clear:N \l__paper_details_tl
    \tl_if_blank:nF {#7}{\__paper_detail:n {#7}}
    \tl_if_blank:nF {#6}{\__paper_detail:n {\url{#6}}}
    \tl_if_empty:NF \l__paper_details_tl
      {\tl_gput_right:Nx \g__paper_author_list_tl {\exp_not:N \thanks{\exp_not:V \l__paper_details_tl}}}
  }
\cs_new_protected:Npn \__paper_collect_email:nnnnnnn #1#2#3#4#5#6#7
  {
    \exp_args:NnV \clist_if_in:nnT {#3}\l__paper_institution_tl
      {
        \tl_if_blank:nF {#4}
          {
            \seq_if_in:NnF \l__paper_emails_seq {#4}
              {
                \seq_put_right:Nn \l__paper_emails_seq {#4}
                \tl_if_empty:NF \l__paper_emails_tl {\tl_put_right:Nn \l__paper_emails_tl {,~}}
                \tl_put_right:Nn \l__paper_emails_tl {#4}
              }
          }
      }
  }
\cs_new_protected:Npn \__paper_lncs_institutes:
  {
    \seq_map_inline:Nn \g__paper_institutions_seq
      {
        \tl_set:Nn \l__paper_institution_tl {##1}
        \tl_clear:N \l__paper_emails_tl
        \seq_clear:N \l__paper_emails_seq
        \seq_map_inline:Nn \g__paper_authors_seq {\__paper_collect_email:nnnnnnn ####1}
        \tl_if_empty:NF \g__paper_institute_list_tl
          {\tl_gput_right:Nn \g__paper_institute_list_tl {~\and~}}
        \tl_gput_right:Nn \g__paper_institute_list_tl {##1}
        \tl_if_empty:NF \l__paper_emails_tl
          {\tl_gput_right:Nx \g__paper_institute_list_tl {\exp_not:n {\\\email}{\exp_not:V \l__paper_emails_tl}}}
      }
    \exp_args:NV \institute \g__paper_institute_list_tl
  }
\NewDocumentCommand \RenderPaperAuthors {}
  {
    \bool_if:NT \g__paper_rendered_bool {\msg_error:nn {paper-authors}{rendered}}
    \seq_if_empty:NT \g__paper_authors_seq {\msg_error:nn {paper-authors}{empty}}
    \bool_gset_true:N \g__paper_rendered_bool
    \str_case:Vn \paperstyle
      {
        {arxiv}{\__paper_arxiv_notes:\cs_set_eq:NN \__paper_render_author:nnnnnnn \__paper_render_arxiv:nnnnnnn}
        {siam}{\cs_set_eq:NN \__paper_render_author:nnnnnnn \__paper_render_article:nnnnnnn}
        {lncs}{\cs_set_eq:NN \__paper_render_author:nnnnnnn \__paper_render_lncs:nnnnnnn}
        {lipics}{\cs_set_eq:NN \__paper_render_author:nnnnnnn \__paper_render_lipics:nnnnnnn}
      }
    \seq_map_inline:Nn \g__paper_authors_seq {\__paper_render_author:nnnnnnn ##1}
    \str_if_eq:VnTF \paperstyle {lipics}
      {
        \exp_args:NV \authorrunning \g__paper_running_tl
        \exp_args:NV \Copyright \g__paper_names_tl
      }
      {\exp_args:NV \author \g__paper_author_list_tl}
    \str_if_eq:VnT \paperstyle {lncs}
      {
        \exp_args:NV \authorrunning \g__paper_running_tl
        \__paper_lncs_institutes:
      }
  }
\NewDocumentCommand \LoadPaperAuthors {}
  {
\PaperAuthor{
  name = {Frank Kammer},
  running-name = {F. Kammer},
  affiliation = {THM, University of Applied Sciences Mittelhessen, Giessen, Germany},
  email = {frank.kammer@mni.thm.de},
  orcid = {0000-0002-2662-3471}
}

\PaperAuthor{
  name = {Johannes Meintrup},
  running-name = {J. Meintrup},
  affiliation = {THM, University of Applied Sciences Mittelhessen, Giessen, Germany},
  email = {johannes.meintrup@mni.thm.de},
  orcid = {0000-0003-4001-1153},
  funding = {Funded by the Deutsche Forschungsgemeinschaft (DFG, German Research Foundation) -- 571642628.}
}

    \seq_if_empty:NF \g__paper_authors_seq {\RenderPaperAuthors}
  }
\NewDocumentCommand \RenderAnonymousAuthors {}
  {
    \str_if_eq:VnTF \paperstyle {lncs}
      {\author{Anonymous}\authorrunning{Anonymous}\institute{}}
      {\author{Anonymous}}
    \AddToHook{begindocument/end}{\hypersetup{pdfauthor={},pdfsubject={}}}
  }
\ExplSyntaxOff

\ifboolexpr{test {\ifnumequal{\anonymousbuild}{1}} and not test {\ifdefstring{\paperstyle}{lipics}}}{%
  \RenderAnonymousAuthors
}{%
  \LoadPaperAuthors
}
\begin{document}
\ifnum\linenumbersbuild=1\relax\linenumbers\else\nolinenumbers\fi
\maketitle
\begin{abstract}
Waiting in temporal graphs may be restricted to designated locations and
limited in duration. We study \emph{Waiting Time Assignment}, which asks
for a minimum number of vertices at which waiting is permitted for one
time step per visit, such that every vertex is reachable from a given
source. We establish optimum-preserving equivalences to variants of
Set Cover, yielding NP-completeness already with three connected snapshots
and a transition from logarithmic approximability with one wait per
witness to strong inapproximability with two waits. Approximation hardness
persists even for a single target. On tree footprints, the problem remains
NP-complete but is fixed-parameter tractable in the number of edges
appearing more than once. Finally, we establish fixed-parameter
tractability for temporal neighbourhood diversity and several temporal
width parameters, whereas hardness persists for temporal modular-width
and temporal cliquewidth at most three.
\ifdefstring{\paperstyle}{lncs}{}{}
\end{abstract}

% !TEX root = ../main.tex
\section{Introduction}\label{sec:intro}
Temporal graphs describe networks whose connections change over time, such as
communication networks with intermittent contacts and transport networks with
scheduled connections~\cite{CasteigtsFQS12,Michail16}. 
Formally, a \emph{temporal graph} is a
sequence of static graphs, called \emph{snapshots}, all sharing a common vertex set
but potentially having different edges. A \emph{temporal walk} traverses these edges
in a time-respecting manner, possibly waiting at intermediate vertices. While
waiting is typically permitted at every vertex and for an arbitrary duration,
in practice both the locations at which waiting is possible and the duration
of a stay may be restricted. For instance, in a transportation network,
vehicles may only stop at designated parking or holding areas, where limited
capacity or operational requirements impose a maximum duration per stay.
Establishing such locations incurs a cost, but a single location may
facilitate several routes through the network. This motivates the problem
of selecting a minimum number of vertices at which waiting is permitted such
that every vertex is reachable from a given source. We call this problem
\emph{Waiting Time Assignment} (\WTA{}). We study the fundamental case in
which waiting is permitted for at most one time step per visit to a selected
vertex, i.e., two consecutive waits are forbidden, but a vertex may be
revisited and used for waiting again. We also consider variants in which only a prescribed set of targets
must be reachable or in which each temporal walk witnessing
reachability of a target (called a \emph{witness}) may contain at most $q$
waiting steps in total at the selected vertices, the latter of
which we denote by $q$-\WTA{}.

\smallpar{Related Work}
Waiting constraints in temporal graphs have primarily been studied in settings
where the constraints themselves are part of the input. Bentert
et al.~\cite{BentertHNN20} give algorithms for computing temporal walks under prescribed
waiting-time constraints, and Brunelli and Viennot~\cite{BrunelliV23} show how to
compute single-source reachability under such constraints in linear time.
In contrast, finding temporal paths with waiting times bounded by some
$\Delta$, so-called $\Delta$-restless temporal paths, is computationally
hard even under strong structural restrictions~\cite{CasteigtsHMZ21,ThejaswiLG25}.
Our problem is also related to the design of temporal networks satisfying
reachability requirements. Examples include temporal
spanners~\cite{CasteigtsPS21,CasteigtsRRZ24,KuritaMSU25}, which retain
reachability while selecting a subset of the available temporal edges, and
the assignment of appearance times to edges~\cite{EnrightMS21}. 
Structural restrictions have been studied extensively in the context of
temporal exploration, e.g., for stars and graphs of bounded pathwidth,
and graphs with few repeated edge appearances~\cite{AkridaMSR21,BodlaenderZ19,BumpusM23}.
Beyond parameters of the footprint, several parameters have
been introduced specifically for temporal graphs. These include temporal
neighbourhood diversity, modular-width, and cliquewidth~\cite{EnrightHLM24}, as
well as vertex- and tree-interval-membership
width~\cite{BumpusM23,ChristodoulouCMST26,EnrightHLM26}. Recent temporal variants of known
meta-theorems based on monadic second-order logic (MSO)~\cite{DoringELS26}
provide a framework for establishing tractability with respect to
several of these parameters.
Related to our line of research are the works of Kutner and Sommer~\cite{KutnerS25},
who model train networks using temporal graphs, and
study the problem of delaying temporal edges 
to satisfy passenger
demands with prescribed arrival deadlines.
Similarly, Meusel et al.~\cite{MeuselMMR26} study the assignment of periodic edge
labels to trees to minimize the total waiting time along fastest
temporal paths between all pairs of vertices.

\smallpar{Our Contribution}
We investigate the computational and approximation complexity of
\WTA{} and $q$-\WTA{}, establishing a close connection between waiting
assignments and classical covering problems.
Already on temporal graphs consisting of three connected snapshots,
\WTA{} is polynomially equivalent to \textsc{Set Cover} via
optimum-preserving reductions.
This equivalence extends to $1$-\WTA{} with an arbitrary number of
snapshots.
More generally, for every fixed $q\geq 1$, $q$-\WTA{} is polynomially
equivalent to a restricted variant of Red--Blue Set Cover, in which
all blue elements must be covered while minimizing the number of
covered red elements.
These equivalences reveal a sharp transition in approximability.
With at most one wait per witness, a greedy algorithm that repeatedly
selects the vertex maximizing the number of newly reachable targets
yields a logarithmic approximation.
Allowing just two waits per witness, however, rules out an
approximation within a factor of $O(2^{(\log n)^{1-\varepsilon}})$
for every fixed $0<\varepsilon<1$, unless P$=$NP, where $n$ is the
number of vertices.
Interestingly, a logarithmic approximation remains possible for
unrestricted \WTA{} when the lifetime, i.e., the number of snapshots,
is at most four.
The strong approximation hardness persists even when only a single
target must be reached and every snapshot is connected.
Regarding parameterized complexity, we establish W[2]-completeness
in the number of selected waiting vertices for \WTA{} with any fixed
lifetime of at least three and for $q$-\WTA{} with any fixed $q\geq 1$.
We next investigate how the structure of the footprint, i.e., the
static graph obtained by taking the union of all snapshots, affects
the complexity of waiting time assignment.
Even on stars with a single target, \WTA{} remains NP-complete,
while for $1$-\WTA{}, trees of radius two suffice to establish
NP-completeness.
Both restrictions remain APX-hard even when each edge appears
in at most six snapshots.
As a positive result, we show that repeated edge appearances are crucial
to the computational complexity on tree footprints.
We give an algorithm running in $O(4^r(n+L+M))$ time, where $r$
is the number of edges appearing more than once, $L$ is the lifetime,
and $M$ is the total number of edge appearances.
Finally, we establish contrasting results for temporal structural
parameters.
For temporal neighbourhood diversity, we obtain fixed-parameter
tractability by showing that selecting at most two waiting vertices
per class of vertices with identical temporal neighbourhoods suffices.
In contrast, \WTA{} remains NP-complete and W[2]-hard even when
both temporal modular-width and temporal cliquewidth are at most
three.
For vertex-interval-membership (VIM) width $\omega$, we develop a dynamic
programming algorithm running in $O(8^\omega(n+L+M))$ time,
exploiting the fact that waiting decisions at vertices whose last
edge appearance has passed need no longer be remembered.
Using temporal monadic second-order logic (MSO), we obtain
additional fixed-parameter tractability results for the treewidth
of the footprint combined with either the lifetime or the maximum
total number of edge appearances incident to a vertex, and for
the width of a supplied tree-interval-membership (TIM) decomposition.

\smallpar{Organization}
Section~\ref{sec:prelim} introduces the necessary preliminaries.
In Section~\ref{sec:cover}, we establish equivalences between
variants of \WTA{} and \textsc{Set Cover} and derive their
complexity and approximation consequences.
Section~\ref{sec:trees} investigates hardness and tractability on
tree footprints, and Section~\ref{sec:widths} addresses temporal
width parameters, including a dynamic programming algorithm
for vertex-interval-membership (VIM) width.
\conference{The appendix contains additional proofs omitted from the main manuscript.}

\section{Preliminaries}\label{sec:prelim}
For integers $k\geq 0$, we denote $[k]\coloneq\{1,\ldots,k\}$.
We write $H_n\coloneq\sum_{i=1}^n 1/i\leq 1+\ln n$ and use $\log$ for
the binary logarithm. 
For a set $X$, we denote by $\mathcal{P}(X)$ its power set, i.e., the family of
all subsets of $X$.
We use standard terminology from parameterized
complexity~\cite{CyganFKLMPPS15} and approximation algorithms.
An \emph{optimum-preserving reduction} transforms an instance into an
instance with the same optimum value in polynomial time and allows
a solution to the resulting instance to be transformed into a
solution to the original instance of no greater cost in polynomial
time. All approximation guarantees within this work concern feasible instances;
in particular, we do not explicitly mention rejecting infeasible instances.

A \emph{temporal graph} $\deftg$ is a sequence of simple undirected
graphs $G_t=(V,E_t)$, called \emph{snapshots}, on a common vertex set $V$. We call $L$
the \emph{lifetime} of \tg{} and $G=(V,\bigcup_{t=1}^L E_t)$ its footprint. 
An
appearance of an edge $e$ is a pair $(e,t)$ with $e\in E_t$. Throughout, we let
$n\coloneq |V|$, $M\coloneq\sum_{t=1}^L |E_t|$, and
$\lambda(e)\coloneq\{t\in[L]:e\in E_t\}$.
A \emph{block of length $\ell$ starting after time $t$} is the sequence
of consecutive snapshots
    $\tg[t,\ell]\coloneq(G_{t+1},\ldots,G_{t+\ell})$
where $0\leq t<t+\ell\leq L$.
We say that two blocks are \emph{consecutive} if the second starts
immediately after the last snapshot of the first.
For the remainder of this section, let $\deftg$
be a temporal graph
with lifetime $L$ and vertex set $V$.
A \emph{waiting assignment} on \tg{} is a set $A\subseteq V$ of vertices at which
waiting is permitted.
An \emph{$A$-admissible temporal walk} from a source $s\in V$ is a sequence
$u_0,\ldots,u_\ell$, where $u_0=s$ and $0\leq\ell\leq L$, such that for every
$t\in[\ell]$, either $\{u_{t-1}, u_t\}\in E_t$ (a move) or $u_{t-1}=u_t\in A$
(a wait), and no two consecutive steps are waits.
We call an $A$-admissible temporal walk $W$ from $s$ to $z$ a \emph{witness} for $z$
and denote by $R(A)$ the set of vertices admitting such a witness, i.e.,
the set of vertices reachable from $s$ under the
waiting assignment $A$. An instance of \WTA{} is a triple
$(\tg,s,Z)$ consisting of a temporal graph \tg{} on $V$, a source $s\in V$,
and a target set $Z\subseteq V$. We seek a minimum-size assignment $A$
such that $Z\subseteq R(A)$. We refer to the restriction
$|Z|=1$ as \emph{single-target \WTA{}}.
Unless stated otherwise, we assume that $Z = V$, i.e.,
we want all vertices to be reachable.
For $q\geq 0$, let $R_q(A)$ denote the set of vertices admitting a witness with
at most $q$ waits. In $q$-\WTA{}, we seek a minimum-size assignment $A$ such that
$Z\subseteq R_q(A)$. Note that $q$ concerns the maximum number of waits
for every witness,
not the number of distinct waiting vertices.
For a target $z\in Z$, we denote by $\mathcal X_z^q$ the
family of waiting assignments of size at most $q$ that admit a
witness to $z$ using at most $q$ waits, that is,
\[
    \mathcal X_z^q\coloneq
    \{X\subseteq V:|X|\leq q,\ z\in R_q(X)\}.
\]
Since a witness with at most $q$ waits uses at most $q$ distinct
waiting vertices, an assignment $A$ is feasible for $q$-\WTA{} if and
only if, for every $z\in Z$, there exists
$X\in\mathcal X_z^q$ with $X\subseteq A$.
We denote the optimum assignment size by $\OPT$, or $\OPT_q$ for
$q$-\WTA{}, with value $\infty$ for infeasible instances. 
The decision variants ask whether an
assignment of size at most a given size $B$ exists,
referred to as the \emph{budget}.
A \emph{first-arrival witness} ends at its first visit to its target.
Observe that
$R(A)=R_{\lfloor L/2\rfloor}(A)$ as each wait must be followed by a move.

The following is a simpler special case of a more general algorithm~\cite{BrunelliV23}\conference{,
and a self-contained proof can be found in Appendix~\ref{app:assignment-verification}}.
\begin{restatable}{lemma}{assignmentVerification}\label{lem:assignment-verification}
Given a source $s\in V$, and a waiting
assignment $A\subseteq V$, the set $R(A)$ can be computed in
$O(n+L+M)$ time.
\end{restatable}
\newcommand{\assignmentVerificationProof}{%
\begin{proof}
For each vertex $u$, store the latest time $m(u)$ at which a witness
reaches $u$ immediately after a move, initially setting $m(s)=0$ and
$m(u)=\infty$ for $u\neq s$.
Traversing an edge $\{u,v\}$
from $u$ to $v$ at time $t$ is possible exactly if
    $m(u)=t-1\lor(u\in A\land m(u)=t-2)$.
The first case equals an immediate move and the second case a
wait followed by a move. Any earlier arrival cannot enable a move at
$t$ since consecutive waits are forbidden.
We test both orientations of each edge in $E_t$ and set $m(v)=t$ for
all resulting destinations after iterating over $E_t$.
By induction on $t$, the stored values are the latest arrival
times after moves. Since every first-arrival witness ends with a move,
$R(A)=\{u\in V:m(u) < \infty\}$ after the last
snapshot. Each snapshot and edge appearance is processed once, and
initialization takes $O(n)$ time.
\end{proof}%
}
\journal{\assignmentVerificationProof}
The decision variants of \WTA{} belong to NP by
Lemma~\ref{lem:assignment-verification}; for $q$-\WTA{}, membership follows
by additionally tracking the number of waits.

An instance of \textsc{Set Cover} is a pair $(U,\mathcal C)$,
where $U$ is a universe and $\mathcal C\subseteq \mathcal{P}(U)$ is a family
of subsets of $U$. The objective is to find a minimum-size subfamily
whose union is $U$.
We use the following well-known results.
\begin{theorem}[{\cite{CyganFKLMPPS15,Chvatal79,DinurS14,AlimontiK00}}]\label{lem:setcover-source}
\textsc{Set Cover} is NP-complete and W[2]-complete parameterized by the
solution size.
The greedy algorithm yields a polynomial-time $H_{|U|}$-approximation,
but approximating \textsc{Set Cover} within a factor of
$(1-\varepsilon)H_{|U|}$ is NP-hard for every fixed $0<\varepsilon<1$.
Moreover, it remains NP-complete and
APX-hard even if every set contains exactly three elements and every
element belongs to exactly two sets.
\end{theorem}
An instance of \textsc{Red--Blue Set Cover} (\RBSC{}) is a triple
$(\mathcal R,\mathcal B,\mathcal F)$, where the universe is partitioned
into red elements $\mathcal R$ and blue elements $\mathcal B$, and
$\mathcal F\subseteq \mathcal{P}({\mathcal R\cup\mathcal B})$ is a family of subsets
of the universe. 
The objective is finding a subfamily $\mathcal F'\subseteq\mathcal F$
covering all blue elements while minimizing
$|\mathcal R\cap\bigcup_{F\in\mathcal F'}F|$.
We denote by $\RBSC_{1,\leq q}$ the restriction in which every set contains
exactly one blue element and at most $q$ red elements.
\begin{theorem}[{\cite{CarrDKM00,DinurS04,ChlamtacMV23}}]\label{lem:rbsc-source}
Approximating \RBSC{} within a factor of
$O(2^{(\log m)^{1-\varepsilon}})$ is NP-hard for every fixed
$0<\varepsilon<1$, where $m$ is the number of sets.
This holds even if every set contains exactly one blue and two
red elements.
\end{theorem}
Two vertices $u,v\in V$ are
\emph{temporal twins} if, for every
$w\notin\{u,v\}$ and every $t\in[L]$, we have $\{u, w\}\in E_t$ exactly if
$\{v, w\}\in E_t$. The \emph{temporal neighbourhood diversity} $d$ is the minimum
number of classes in a partition of $V$ into pairwise temporal
twins~\cite{EnrightHLM24}. In each snapshot, every class induces either a clique
or an independent set, and between two classes either all possible edges
are present or none.

We use the definitions of \emph{temporal modular-width} and
\emph{temporal cliquewidth} of Enright et al.~\cite{EnrightHLM24}.
A set $X\subseteq V$ is a \emph{temporal module} if, at every time
$t\in[L]$, all vertices in $X$ have the same neighbours outside $X$.
A \emph{temporal modular decomposition} of \tg{} recursively partitions
$V$ into temporal modules until only singleton sets remain.
The \emph{width} of such a decomposition is the maximum number of modules
into which a set is partitioned in any decomposition step.
The \emph{temporal modular-width} of \tg{} is the
minimum width of any temporal modular decomposition of \tg{}.
Since we do not explicitly use temporal cliquewidth, but only the fact
that it is upper-bounded by temporal modular-width~\cite{EnrightHLM24},
we give only a brief description of this parameter.
The \emph{temporal cliquewidth} of \tg{} is the
minimum number of vertex labels required to construct \tg{} using
the creation of labelled vertices, disjoint unions, relabelling,
and the addition of all edges between distinct label classes at
specified times.
For a vertex $u$ incident with at least one edge appearance, let $\alpha(u)$
and $\beta(u)$ denote its first and last incident appearance times,
respectively. We call $[\alpha(u),\beta(u)]$ its \emph{active interval}.
The \emph{vertex-interval-membership} (VIM) decomposition~\cite{BumpusM23}
of \tg{} consists of a path with one bag $F_t$ for
each time step $t\in[L]$, arranged in chronological order.
Each bag $F_t$ contains all vertices whose active interval
contains $t$, i.e., $F_t\coloneq\{u\in V:\alpha(u)\leq t\leq\beta(u)\}$.
Vertices without incident edge appearances belong to no bag.
Thus, every non-isolated vertex belongs to a consecutive sequence
of bags, and the endpoints of every edge of the footprint appear
together in at least one bag.
The \emph{vertex-interval-membership width} (VIM width) of \tg{}
is the maximum bag size of its VIM decomposition, i.e.,
$\omega\coloneq\max_{t\in[L]}|F_t|$.

\newcommand{\treeDecompositionDefinition}{%
A \emph{tree decomposition}
of $G$ is a tree $T$
with bags $B_i\subseteq V$ for $i\in V(T)$ such that the following
properties hold:
\begin{enumerate}
    \item Every vertex $u\in V$ is contained in at least one bag.
    \item For every edge $\{u,v\}\in E$, there is a bag containing
        both $u$ and $v$.
    \item For every vertex $u\in V$, the nodes of $T$ whose bags
        contain $u$ induce a connected subtree of $T$.
\end{enumerate}%
}
\newcommand{\treewidthDefinition}{%
The \emph{treewidth} $\tw(G)$ is the minimum of
$\max_{i\in V(T)}|B_i|-1$ over all tree decompositions of $G$.%
}
\newcommand{\timDecompositionDefinition}{%
A \emph{tree-interval-membership} (TIM) decomposition~\cite{EnrightHLM26}
of \tg{} is a tuple $(T,(B_i)_{i\in V(T)},\tau)$,
where $T$ is a directed graph whose underlying undirected graph is
a forest, each node $i\in V(T)$ is associated with a bag
$B_i\subseteq V$ and a time label $\tau(i)\in[L]$, and the following
properties hold:
\begin{enumerate}
    \item For every $t\in[L]$, the bags with time label $t$ form
        a partition of $V$.
    \item Every connected component of $G_t$ is contained in a bag
        with time label $t$.
    \item For any two nodes $i,j\in V(T)$, there is a directed edge
        $(i,j)$ in $T$ exactly if $\tau(j)=\tau(i)+1$ and
        $B_i\cap B_j\neq\varnothing$.
\end{enumerate}
If the footprint is connected, the underlying undirected graph
of $T$ is a tree.
The \emph{width} of this TIM decomposition is
$\max_{i\in V(T)}|B_i|$, which is at least the size of
the largest connected component among all snapshots.%
}
\journal{\treeDecompositionDefinition
\treewidthDefinition

\timDecompositionDefinition}
\conference{Appendix~\ref{app:mso} defines additional
parameters mentioned in Theorem~\ref{thm:logical}.}

\section{Equivalences to Set Cover Variants}\label{sec:cover}
We first present results via \textsc{Set Cover} reductions,
followed by reductions involving \textsc{Red--Blue Set Cover}.

\smallpar{Set Cover}
On temporal graphs of lifetime $L\leq 2$, \WTA{} is solvable in polynomial
time since waiting at the source is the only waiting decision that can
affect reachability.

\begin{theorem}\label{thm:sc}\label{thm:connected-three}
The following polynomial-time optimum-preserving reductions exist:
\begin{enumerate}
    \item From \textsc{Set Cover} to \WTA{} and $q$-\WTA{} for
    every fixed lifetime $L\geq 3$ and every $q\geq 1$, even
    with connected snapshots.
    \item From $1$-\WTA{} with arbitrary lifetime and from
    \WTA{} restricted to lifetime $L\leq 3$ to
    \textsc{Set Cover}.
\end{enumerate}
\end{theorem}
\begin{proof}
Let $(U,\mathcal C)$ be a \textsc{Set Cover} instance with
$U=\{e_1,\ldots,e_k\}$ and $\mathcal C=\{C_1,\ldots,C_m\}$.
We may assume that $U$ is non-empty and that every element occurs
in at least one set since the remaining cases are trivial.
We may further assume that $m\geq L-3$ by duplicating sets if
necessary, which does not affect the optimum.
We first construct three snapshots $G_1,G_2,G_3$.
Their common vertex set $V$ consists of the source $s$, an auxiliary
vertex $b$, a vertex $x_i$ for each set $C_i$, and a vertex $y_j$ for
each element $e_j$.
The snapshots $G_t=(V,E_t)$ have edge sets
\begin{align*}
    E_1 &= \{\{s,x_i\}:i\in[m]\}\cup\{\{x_1,b\}\}
           \cup\{\{b,y_j\}:j\in[k]\},\\
    E_2 &= \{\{b,u\}:u\in V\setminus\{b\}\},\\
    E_3 &= \{\{s,b\}\}\cup\{\{s,x_i\}:i\in[m]\}
           \cup\{\{x_i,y_j\}:e_j\in C_i\}.
\end{align*}
All vertices except those representing elements of $U$ are reachable
without waiting.
Figure~\ref{fig:setcover-connected} shows the three snapshots for
two sets.

\begin{figure}
    \centering
    \begin{tikzpicture}[wta figure, x=0.8cm, y=0.5cm]

        % Vertices of the three snapshots
        \foreach \k in {1,2,3}{
            \begin{scope}[xshift={3.6cm*(\k-1)}]
                \node at (0,2.65) {$G_{\k}$};

                \node[wta source,label=above:$s$]
                    (s\k) at (0,1.85) {};
                \node[wta private,label=above right:$b$]
                    (b\k) at (0,0.95) {};
                \node[wta waiting,label=left:$x_1$]
                    (x\k1) at (-1.15,0.95) {};
                \node[wta waiting,label=right:$x_2$]
                    (x\k2) at (1.15,0.95) {};

                \foreach \j in {1,2,3}{
                    \node[wta target,label=below:{$y_{\j}$}]
                        (y\k\j) at ({1.4*(\j-2)},0) {};
                }
            \end{scope}
        }

        % Snapshot G_1
        \draw[wta edge] (s1) -- (x12);
        \draw[wta edge] (x11) -- (b1);
        \draw[wta edge] (b1) -- (y11);
        \draw[wta edge] (b1) -- (y12);
        \draw[wta edge] (b1) -- (y13);

        % Witness: move from s to x_1
        \draw[wta move] (s1) -- (x11);

        % Snapshot G_2
        \draw[wta edge] (b2) -- (s2);
        \draw[wta edge] (b2) -- (x21);
        \draw[wta edge] (b2) -- (x22);
        \draw[wta edge] (b2) -- (y21);
        \draw[wta edge] (b2) -- (y22);
        \draw[wta edge] (b2) -- (y23);

        % Witness: wait at x_1
        \draw[wta wait] (x21.135)
            to[out=135,in=225,looseness=14]
            (x21.225);

        % Snapshot G_3
        \draw[wta edge] (s3) -- (b3);
        \draw[wta edge] (s3) -- (x31);
        \draw[wta edge] (s3) -- (x32);
        \draw[wta edge] (x31) -- (y32);
        \draw[wta edge] (x32) -- (y32);
        \draw[wta edge] (x32) -- (y33);

        % Witness: move from x_1 to y_1
        \draw[wta move] (x31) -- (y31);

    \end{tikzpicture}
    \caption{The connected snapshots for $C_1=\{e_1,e_2\}$ and
        $C_2=\{e_2,e_3\}$.
        Orange vertices represent sets, purple targets represent elements,
        and the white vertex $b$ is auxiliary.
        The witness $s,x_1,x_1,y_1$ is drawn in bold, with solid moves
        and a dashed loop representing the wait at $x_1$ in $G_2$.}
    \label{fig:setcover-connected}
\end{figure}
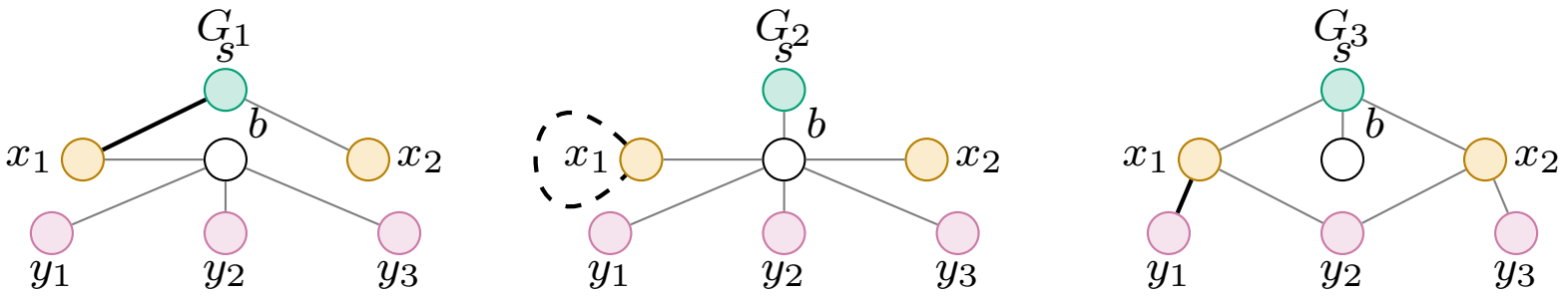

After the first step, a walk is either at some $x_i$ or, if $s\in A$,
at $s$.
Every move in the second step leads to $b$, from which no element
vertex can be reached in the third step. Moreover, waiting at $s$
in the second step would require two consecutive waits, which is
forbidden.
Thus, every witness for an element vertex $y_j$ within the first
three time steps has the form $s,x_i,x_i,y_j$, where $x_i\in A$ and
$e_j\in C_i$.
To extend the construction to lifetime $L$, we append $L-3$
spanning stars centered at distinct set vertices, i.e.,
\[
    E_t=\{\{x_{t-3},u\}:u\in V\setminus\{x_{t-3}\}\}
    \quad\text{for }4\leq t\leq L.
\]
Observe that no walk can occupy any vertex $x_i$, $i\in[m]$,
at the end of the third time step, regardless of the waiting
assignment.
Inductively, after processing any appended snapshot, a witness
can only occupy a vertex reachable at the end of the third time
step or the center of an already processed star.
Thus, every move in an appended snapshot leads to its center.
Hence, no additional element vertex becomes reachable, and al
snapshots remain connected.
Consequently, for the resulting temporal graph $\tg$, we have
\[
    R(A)=V \iff \bigcup_{i:x_i\in A} C_i=U.
\]
A set cover $\mathcal C'\subseteq\mathcal C$ therefore maps to the
assignment $A=\{x_i:C_i\in\mathcal C'\}$ of the same size, while any
feasible assignment $A$ maps to the set cover $\{C_i:x_i\in A\}$
of size at most $|A|$.
Since all vertices reachable under $A$ admit witnesses with at most
one wait, the reduction also applies to $q$-\WTA{} for every
$q\geq 1$.
For the reverse direction, let $(\tg,s,Z)$ be a $1$-\WTA{} instance
on vertex set $V$ with arbitrary lifetime.
Since every witness uses at most one wait, for every assignment
$A$ we have
\[
    R_1(A)=R_1(\varnothing)\cup\bigcup_{u\in A}R_1(\{u\}).
\]
We construct a \textsc{Set Cover} instance with universe
$U=Z\setminus R_1(\varnothing)$ and one set
$C_u=R_1(\{u\})\cap U$ for every $u\in V$.
An assignment is feasible exactly if the corresponding sets cover
$U$.
The sets are computable in polynomial time by tracking the number of waits
in the algorithm of Lemma~\ref{lem:assignment-verification}, yielding an
optimum-preserving reduction.
Since \WTA{} and $1$-\WTA{} coincide for $L\leq 3$, the reverse
reduction also applies to \WTA{} restricted to these lifetimes.
\end{proof}

\begin{corollary}\label{thm:fourapprox}
$1$-\WTA{} and \WTA{} restricted to lifetime $L\leq 4$ admit
polynomial-time $H_n$-approximations via greedy algorithms.
\end{corollary}
\begin{proof}
By Theorem~\ref{thm:sc}, $1$-\WTA{} admits an optimum-preserving
reduction to \textsc{Set Cover}, whose greedy algorithm yields
an $H_n$-approximation by Theorem~\ref{lem:setcover-source}.
Let $(\tg,s,Z)$ be a \WTA{} instance on vertex set $V$ with lifetime $L\leq 4$.
For $L\leq 3$, the claim follows from Theorem~\ref{thm:connected-three}.
For $L=4$, every first-arrival witness containing two waits must have the
action sequence wait--move--wait--move, with the first wait at $s$.
We distinguish two cases, depending on if $s$ is selected or not.

\smallpar{Case 1: $s\notin A$}
Every first-arrival witness uses at most one wait, and hence
\[
    R(A)=R(\varnothing)\cup\bigcup_{u\in A}R(\{u\}).
\]
As in the proof of Theorem~\ref{thm:connected-three}, we construct a
\textsc{Set Cover} instance with universe
$U=Z\setminus R(\varnothing)$ and sets $R(\{u\})\cap U$
for every $u\in V\setminus\{s\}$.
If the instance is feasible, we compute an $H_n$-approximate set cover
via a greedy algorithm (Theorem~\ref{lem:setcover-source})
and obtain a feasible waiting assignment $A_1$ by selecting the vertices
corresponding to the chosen sets.
If there exists an optimal waiting assignment $A^*$ with $s\notin A^*$,
then $A^*$ induces a set cover of size at most $\OPT$, and hence
$|A_1|\leq H_n\OPT$.

\smallpar{Case 2: $s\in A$}
Every first-arrival witness uses at most one waiting vertex other than
$s$, and hence
\[
    R(A)=R(\{s\})\cup\bigcup_{u\in A\setminus\{s\}}R(\{s,u\}).
\]
We construct a \textsc{Set Cover} instance with universe
$U=Z\setminus R(\{s\})$ and sets $R(\{s,u\})\cap U$
for every $u\in V\setminus\{s\}$.
If the instance is feasible, we compute an $H_n$-approximate set cover
via a greedy algorithm
and obtain a feasible waiting assignment $A_2$ by selecting $s$ and
the vertices corresponding to the chosen sets.
If there exists an optimal waiting assignment $A^*$ with $s\in A^*$,
then $A^*\setminus\{s\}$ induces a set cover of size at most $\OPT-1$,
and hence
\[
    |A_2|\leq 1+H_n(\OPT-1)\leq H_n\OPT.
\]
As every optimal waiting assignment either contains $s$ or does not,
at least one of the two cases gives us a feasible waiting assignment of
size at most $H_n\OPT$.
Returning the cheaper of the two assignments concludes the proof.
\end{proof}

We next establish matching W[2]-membership results for any fixed
positive number of waits per witness and any fixed lifetime.
\begin{theorem}\label{thm:w2complete}
For every fixed lifetime $L\geq 3$, \WTA{} is W[2]-complete
parameterized by the assignment budget $B$.
The same holds for $q$-\WTA{} for every fixed $q\geq 1$.
Both results hold even with connected snapshots.
\end{theorem}
\begin{proof}
Hardness in both cases follows from the W[2]-hardness of
\textsc{Set Cover} and the optimum-preserving reductions of
Theorem~\ref{thm:sc}.
For membership, we first consider $q$-\WTA{} and use the
weighted circuit characterization of W[2]~\cite{CyganFKLMPPS15}.
Recall that weighted satisfiability of Boolean circuits of constant
depth and weft at most two belongs to W[2] when parameterized by
the weight of the satisfying assignment, where the weft is the
maximum number of gates with unbounded fan-in on any input--output
path.
For every vertex $v\in V$, we introduce a Boolean variable $x_v$.
A waiting assignment $A\subseteq V$ corresponds to the Boolean
assignment in which $x_v$ is true exactly if $v\in A$.
The weight of this Boolean assignment is therefore $|A|$.
By the definition of $\mathcal X_z^q$, a waiting assignment $A$
is feasible if and only if its corresponding Boolean assignment
satisfies
\[
    \bigwedge_{z\in Z}
    \bigvee_{X\in\mathcal X_z^q}
    \bigwedge_{v\in X} x_v.
\]
In other words, for every target $z\in Z$, there must exist a
witness set $X\in\mathcal X_z^q$ such that all vertices of $X$
belong to $A$.
The corresponding Boolean circuit consists of three layers of gates.
The first layer contains an AND gate for every witness set
$X\in\mathcal X_z^q$ of every target $z\in Z$.
Since $|X|\leq q$, each such gate receives at most $q$ input
variables and thus has bounded fan-in for fixed $q$.
The second layer contains an OR gate for every target $z\in Z$,
and the third layer consists of a single AND gate.
Gates in the second and third layers may have unbounded fan-in.
Thus, the circuit has constant depth and weft at most two.
Moreover, for fixed $q$, there are only polynomially many subsets
of $V$ of size at most $q$, and membership in $\mathcal X_z^q$
can be tested in polynomial time by tracking the number of waits
in the algorithm of Lemma~\ref{lem:assignment-verification}.
While weighted circuit satisfiability asks for an assignment of
weight exactly $B$, our decision variant asks for a waiting
assignment of size at most $B$. However, adding vertices to a
waiting assignment cannot decrease the set of reachable targets.
Thus, any feasible assignment of size at most $B$ can be extended
to one of size exactly $B$.
Hence, we obtain a polynomial-time, parameter-preserving reduction
to weighted circuit satisfiability, establishing membership in W[2].
As $R(A)=R_{\lfloor L/2\rfloor}(A)$, membership also follows for
\WTA{} with fixed lifetime.
\end{proof}

\smallpar{Red--Blue Set Cover}
While $1$-\WTA{} is equivalent to \textsc{Set Cover}, allowing any fixed
number of waits per witness yields an equivalence to restricted variants
of \RBSC{}.
We first show how to express waiting assignments as solutions to
\RBSC{} instances.
For the reverse direction, we introduce gadgets that encode the
selection of red elements through waiting decisions.
\begin{lemma}\label{lem:wta-to-rbsc}
For every fixed $q\geq 1$, there is a polynomial-time optimum-preserving
reduction from $q$-\WTA{} to $\RBSC_{1,\leq q}$.
\end{lemma}
\begin{proof}
We first reduce $q$-\WTA{} to $\RBSC_{1,\leq q}$.
Let $(\tg,s,Z)$ be the input instance on vertex set $V$
and lifetime $L$.
Recall that $\mathcal X_z^q$ is the family of all vertex sets $X$
of size at most $q$ such that $z\in R_q(X)$.
Introduce a red element $r_u$ for every vertex $u\in V$, a blue element
$b_z$ for every target $z\in Z$, and a set
$\{b_z\}\cup\{r_u:u\in X\}$
for every $z\in Z$ and every $X\in\mathcal X_z^q$.
A feasible assignment $A$ supplies a set for every blue element, whose
red union has size at most $|A|$. 
Conversely, let $\mathcal F'\subseteq\mathcal F$ be a solution to the
$\RBSC_{1,\leq q}$ instance $(\mathcal R,\mathcal B,\mathcal F)$.
Selecting the vertices corresponding to the covered red elements,
that is,
    $A=\{u\in V:r_u\in\bigcup_{F\in\mathcal F'}F\}$,
gives us a feasible waiting assignment of the same cost.
In particular, for every $z\in Z$, a set in $\mathcal F'$ covering $b_z$
corresponds to some $X\in\mathcal X_z^q$ with $X\subseteq A$.
The construction time is polynomial for fixed $q$: there are $O(n^q)$
candidate subsets whose reachability sets can be computed in polynomial
time.
\end{proof}

For the reverse direction, we introduce two gadget constructions that we use
throughout this section.
For both gadget definitions, let $\deftg$
be a temporal graph with source $s \in V$.

A \emph{corridor} in a block $\tg[t,\ell]$ consists of distinct
vertices $c_t,\ldots,c_{t+\ell}$, called \emph{corridor vertices}, and edges
$\{c_{t'-1}, c_{t'}\}$ appearing at time $t'$ for every $t<t'\leq t+\ell$.
Thus, a witness reaching $c_t$ at time $t$ can reach every subsequent
corridor vertex $c_{t'}$ without waits.

\begin{figure}
    \centering
    \begin{tikzpicture}[wta figure, x=0.85cm, y=0.8cm]

        % Common time labels
        \node[font=\tiny] at (0,0.55) {$t$};
        \foreach \i in {1,...,9}
            \node[font=\tiny] at (\i,0.55) {$t+\i$};

        % (a) Corridor
        \node[anchor=east] at (-0.35,0) {\textbf{(a)}};

        \node[wta vertex,label=below:$c_t$] (c0) at (0,0) {};
        \foreach \i in {1,...,9}
            \node[wta vertex,label=below:{$c_{t+\i}$}]
                (c\i) at (\i,0) {};

        \foreach \i in {1,...,9}{
            \pgfmathtruncatemacro{\j}{\i-1}
            \draw[wta move] (c\j) -- (c\i);
        }

        % (b) 3-wait gadget
        \node[anchor=east] at (-0.35,-1.1) {\textbf{(b)}};

        \node[wta vertex,label=below:$u$]     (w0) at (0,-1.1) {};
        \node[wta waiting,label=below:$x_1$] (w1) at (1,-1.1) {};
        \node[wta waiting,label=below:$x_1$] (w2) at (2,-1.1) {};
        \node[wta private,label=below:$a_1$] (w3) at (3,-1.1) {};
        \node[wta waiting,label=below:$x_2$] (w4) at (4,-1.1) {};
        \node[wta waiting,label=below:$x_2$] (w5) at (5,-1.1) {};
        \node[wta private,label=below:$a_2$] (w6) at (6,-1.1) {};
        \node[wta waiting,label=below:$x_3$] (w7) at (7,-1.1) {};
        \node[wta waiting,label=below:$x_3$] (w8) at (8,-1.1) {};
        \node[wta vertex,label=below:$v$]     (w9) at (9,-1.1) {};

        \foreach \i/\j in {0/1,2/3,3/4,5/6,6/7,8/9}
            \draw[wta move] (w\i) -- (w\j);

        \foreach \i/\j in {1/2,4/5,7/8}
            \draw[wta wait] (w\i) -- (w\j);

    \end{tikzpicture}
    \caption{The two gadgets used in our reductions.
        (a) A corridor in $\tg[t,9]$, traversable without waiting.
        (b) A $3$-wait gadget with orange waiting vertices $x_1,x_2,x_3$
        and white private vertices $a_1,a_2$.
        Each column represents the position after the indicated time.
        Solid edges represent moves and dashed segments represent waits,
        with repeated labels referring to the same vertex.
        Traversing the $3$-wait gadget requires
        $\{x_1,x_2,x_3\}\subseteq A$.}
    \label{fig:gadgets}
\end{figure}
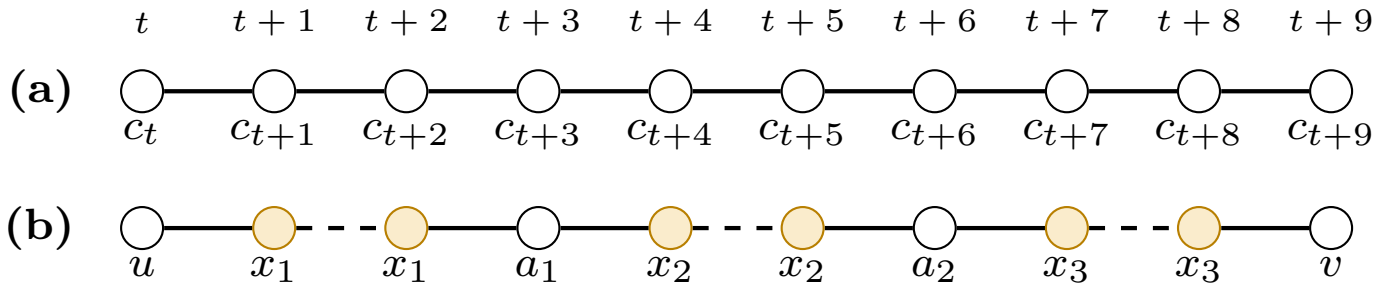

For $d\geq 1$, a \emph{$d$-wait gadget} connects a vertex $u$ (called the \emph{entry vertex}) to a vertex
$v$ (called the \emph{exit vertex})
through a sequence of distinct vertices $x_1,\ldots,x_d$, called
its \emph{waiting vertices}, all distinct from $u$ and $v$.
To construct the gadget in $\tg[t,3d]$, we introduce $d-1$ new vertices
$a_1,\ldots,a_{d-1}$, which we call the \emph{private vertices} of the
gadget, and add the following edges.
\begin{align*}
    &\{u, x_1\}       &&\text{at time }t+1,\\
    &\{x_j, a_j\}     &&\text{at time }t+3j,\quad j\in[d-1],\\
    &\{a_j, x_{j+1}\} &&\text{at time }t+3j+1,\quad j\in[d-1],\\
    &\{x_d, v\}       &&\text{at time }t+3d.
\end{align*}
The entry and exit vertices may coincide.
We require that no other edges are incident with the waiting or private
vertices during $\tg[t,3d]$.
Furthermore, every private vertex is distinct from the source and
isolated in every snapshot preceding the block.
While waiting vertices may occur in multiple gadgets, the private
vertices of different gadgets are pairwise distinct.
See Figure~\ref{fig:gadgets} for visualizations of both gadgets.

We obtain the following observation.

\begin{observation}\label{lem:waiting-block}
Let $A$ be a waiting assignment of \tg{}. A witness at the entry vertex
of a $d$-wait gadget at time $t$
can traverse the gadget and reach its exit at time $t+3d$
if and only if all its waiting vertices belong to $A$.
Every witness traversing its last edge towards the exit must
have traversed the entire gadget.
\end{observation}

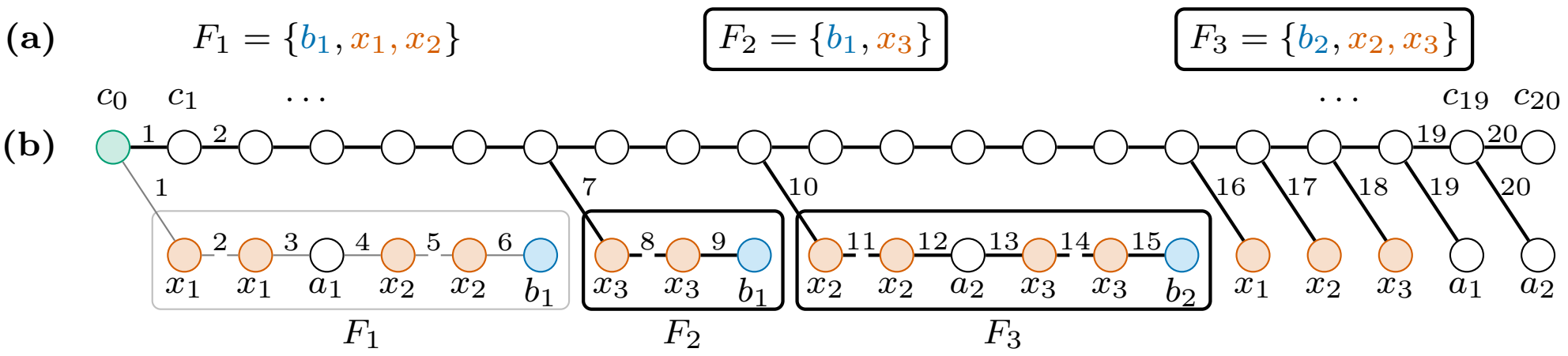
\begin{figure}
    \centering
    \begin{tikzpicture}[wta figure, x=0.58cm, y=0.8cm]

        % (a) RBSC instance
        \node[anchor=east] at (-0.55,1.1) {\textbf{(a)}};

        \node at (3,1.1) {
            $F_1=\{\textcolor{ioBlue}{b_1},
            \textcolor{ioVermillion}{x_1,x_2}\}$
        };
        \node[wta selected set] at (10,1.1) {
            $F_2=\{\textcolor{ioBlue}{b_1},
            \textcolor{ioVermillion}{x_3}\}$
        };
        \node[wta selected set] at (17,1.1) {
            $F_3=\{\textcolor{ioBlue}{b_2},
            \textcolor{ioVermillion}{x_2,x_3}\}$
        };

        % (b) WTA instance
        \node[anchor=east] at (-0.55,0) {\textbf{(b)}};

        % Continuous corridor: c_0,...,c_20
        \foreach \i in {0,...,20}{
            \ifnum\i=0
                \node[wta source] (c\i) at (\i,0) {};
            \else
                \node[wta vertex] (c\i) at (\i,0) {};
            \fi
        }
        \foreach \i in {0,1,19,20}{
            \node[above=1pt] at (c\i.north) {$c_{\i}$};
        }

        % Omitted internal corridor labels
        \node at (2.75,0.48) {$\cdots$};
        \node at (17.25,0.48) {$\cdots$};

        \foreach \i in {1,...,20}{
            \pgfmathtruncatemacro{\j}{\i-1}
            \draw[wta move] (c\j) -- (c\i);
        }

        % Time labels at the beginning and end of the corridor
        \foreach \i in {1,2,19,20}{
            \pgfmathtruncatemacro{\j}{\i-1}
            \path (c\j) -- node[wta time label] {$\i$} (c\i);
        }

        % Rectangles enclosing the three gadgets
        \draw[wta gadget box] (0.55,-0.65) rectangle (6.40,-1.65);
        \node at (3.5,-1.9) {$F_1$};

        \draw[wta selected gadget] (6.60,-0.65) rectangle (9.40,-1.65);
        \node at (8,-1.9) {$F_2$};

        \draw[wta selected gadget] (9.60,-0.65) rectangle (15.40,-1.65);
        \node at (12.5,-1.9) {$F_3$};

        % F_1: 2-wait gadget
        \node[wta red element,label=below:$x_1$] (f11) at (1,-1.1) {};
        \node[wta red element,label=below:$x_1$] (f12) at (2,-1.1) {};
        \node[wta private,label=below:$a_1$] (f13) at (3,-1.1) {};
        \node[wta red element,label=below:$x_2$] (f14) at (4,-1.1) {};
        \node[wta red element,label=below:$x_2$] (f15) at (5,-1.1) {};
        \node[wta blue element,label=below:$b_1$]  (f16) at (6,-1.1) {};

        \draw[wta edge] (c0) --
            node[wta time label,xshift=3pt] {$1$} (f11);
        \draw[wta unused wait] (f11) --
            node[wta time label] {$2$} (f12);
        \draw[wta edge] (f12) --
            node[wta time label] {$3$} (f13);
        \draw[wta edge] (f13) --
            node[wta time label] {$4$} (f14);
        \draw[wta unused wait] (f14) --
            node[wta time label] {$5$} (f15);
        \draw[wta edge] (f15) --
            node[wta time label] {$6$} (f16);

        % F_2: 1-wait gadget
        \node[wta red element,label=below:$x_3$] (f21) at (7,-1.1) {};
        \node[wta red element,label=below:$x_3$] (f22) at (8,-1.1) {};
        \node[wta blue element,label=below:$b_1$]  (f23) at (9,-1.1) {};

        \draw[wta move] (c6) --
            node[wta time label,xshift=3pt] {$7$} (f21);
        \draw[wta wait] (f21) --
            node[wta time label] {$8$} (f22);
        \draw[wta move] (f22) --
            node[wta time label] {$9$} (f23);

        % F_3: 2-wait gadget
        \node[wta red element,label=below:$x_2$] (f31) at (10,-1.1) {};
        \node[wta red element,label=below:$x_2$] (f32) at (11,-1.1) {};
        \node[wta private,label=below:$a_2$] (f33) at (12,-1.1) {};
        \node[wta red element,label=below:$x_3$] (f34) at (13,-1.1) {};
        \node[wta red element,label=below:$x_3$] (f35) at (14,-1.1) {};
        \node[wta blue element,label=below:$b_2$]  (f36) at (15,-1.1) {};

        \draw[wta move] (c9) --
            node[wta time label,xshift=3pt] {$10$} (f31);
        \draw[wta wait] (f31) --
            node[wta time label] {$11$} (f32);
        \draw[wta move] (f32) --
            node[wta time label] {$12$} (f33);
        \draw[wta move] (f33) --
            node[wta time label] {$13$} (f34);
        \draw[wta wait] (f34) --
            node[wta time label] {$14$} (f35);
        \draw[wta move] (f35) --
            node[wta time label] {$15$} (f36);

        % Cleanup snapshots
        \node[wta red element,label=below:$x_1$] (r1) at (16,-1.1) {};
        \node[wta red element,label=below:$x_2$] (r2) at (17,-1.1) {};
        \node[wta red element,label=below:$x_3$] (r3) at (18,-1.1) {};
        \node[wta private,label=below:$a_1$] (r4) at (19,-1.1) {};
        \node[wta private,label=below:$a_2$] (r5) at (20,-1.1) {};

        \draw[wta move] (c15) --
            node[wta time label,xshift=3pt] {$16$} (r1);
        \draw[wta move] (c16) --
            node[wta time label,xshift=3pt] {$17$} (r2);
        \draw[wta move] (c17) --
            node[wta time label,xshift=3pt] {$18$} (r3);
        \draw[wta move] (c18) --
            node[wta time label,xshift=3pt] {$19$} (r4);
        \draw[wta move] (c19) --
            node[wta time label,xshift=3pt] {$20$} (r5);

    \end{tikzpicture}
    \caption{Reduction from $\RBSC_{1,\leq 2}$
        to $2$-\WTA{}.
        (a) An instance with three red elements, two blue elements,
        and three sets, where $F_2$ and $F_3$ form an optimal cover.
        (b) Temporal graph with source $s=c_0$.
        Red and blue vertices represent red and blue elements, respectively. White vertices $a_1,a_2$ are private.
        The vertices at the top form the corridor.
        Rectangles enclose the three wait gadgets, followed by
        five cleanup snapshots.
        Solid edges represent edge appearances and dashed segments
        represent waits, edge labels are time steps.
        Labels in the interior of the corridor
        are omitted. 
        Thick paths are witnesses to blue vertices
        under optimal assignment $A=\{x_2,x_3\}$.}
    \label{fig:rbsc}
\end{figure}

The main idea is to represent every set by a wait gadget whose exit
vertex represents its blue element and whose waiting vertices
represent its red elements.
Figure~\ref{fig:rbsc} illustrates the construction.

\begin{lemma}\label{lem:rbsc-to-wta}
For every $q\geq 1$, there are polynomial-time optimum-preserving reductions
from $\RBSC_{1,\leq q}$ to both $q$-\WTA{} and \WTA{}, even for unbounded $q$.
The reductions produce temporal graphs with at most two edges per snapshot.
\end{lemma}
\begin{proof}
Let $(\mathcal R,\mathcal B,\mathcal F)$ be
an instance of $\RBSC_{1,\leq q}$. If some blue element occurs in no set,
we return an infeasible instance with two isolated vertices.
We may additionally assume that every set contains at least one
red element, since any blue element $b$ with $\{b\}\in\mathcal F$
can be covered at no cost and hence discarded along with all sets
containing it.
If no blue elements remain, we return a single snapshot consisting
only of the source, which is reachable with the empty assignment.
We remove unused red elements and identify each remaining element with a vertex.
For every set $F\in\mathcal F$, let $d_F\coloneq|F|-1$ denote
the number of red elements in $F$.
We construct a temporal graph $\deftg$ of lifetime
    $L\coloneq|\mathcal R|+\sum_{F\in\mathcal F}(4d_F-1)$.
We introduce a corridor $c_0,\ldots,c_L$ in $\tg[0,L]$ and set
$s=c_0$.
We partition the first $3\sum_{F\in\mathcal F}d_F$ snapshots into
consecutive blocks, one for each set $F\in\mathcal F$, in an arbitrary
order.
For a set $F=\{b,x_1,\ldots,x_{d_F}\}$, where $b$ is blue and the
$x_j$ are red, let $\tg[t,3d_F]$ be its corresponding block.
Within this block, we construct a $d_F$-wait gadget with entry vertex
$c_t$, exit vertex $b$, and waiting vertices $x_1,\ldots,x_{d_F}$.
Let $\mathcal Q$ denote the set of all private vertices introduced by
the gadgets. The remaining $|\mathcal R|+|\mathcal Q|$ snapshots
are used to make all red and private vertices reachable without waiting.
To this end, we assign each vertex $u\in\mathcal R\cup\mathcal Q$ a
distinct remaining snapshot and add the edge $\{c_{t'-1}, u\}$ at its assigned
time $t'$. We refer to these snapshots as \emph{cleanup snapshots}.
Consequently, all non-blue vertices are reachable without waiting.

We claim that a blue vertex $b$ is reachable under an assignment $A$
if and only if there exists a set $F\in\mathcal F$ with $b\in F$ and
$F\cap\mathcal R\subseteq A$.
Every first-arrival witness to $b$ must traverse the last edge of some
gadget with exit vertex $b$. By Observation~\ref{lem:waiting-block},
all waiting vertices of this gadget must belong to $A$.
Conversely, if $F\cap\mathcal R\subseteq A$, a witness can follow the
corridor to the entry vertex of the corresponding $d_F$-wait gadget
and traverse it to reach $b$ using exactly $d_F\leq q$ waits.
Consequently, any feasible assignment, even with an unrestricted
number of waits per witness, maps to an \RBSC{} solution using only
its selected red vertices.
Conversely, the red union of any \RBSC{} solution gives an assignment
with witnesses containing at most $q$ waits. Thus,
    $\OPT_{\RBSC}=\OPT_q=\OPT$.
Every snapshot contains its corridor edge and at most one additional
edge. For fixed $q$, the number of vertices and the lifetime are
linear in $|\mathcal F|$.
For unbounded $q$, both are $O(\sum_{F\in\mathcal F}|F|)$,
and the construction takes polynomial time.
\end{proof}

The following theorem is an immediate consequence of
Lemmas~\ref{lem:wta-to-rbsc} and~\ref{lem:rbsc-to-wta}.
\begin{theorem}\label{thm:equivalence}
For every fixed $q\geq 1$, $q$-\WTA{} and $\RBSC_{1,\leq q}$ are polynomially
equivalent via optimum-preserving reductions.
\end{theorem}
By Corollary~\ref{thm:fourapprox}, $1$-\WTA{} admits a logarithmic
approximation via the greedy algorithm, which repeatedly selects
the vertex maximizing the number of newly reachable targets.
This works because each selected vertex contributes a fixed set of
reachable targets, independently of the other selected vertices:
combining waiting permissions cannot make a target reachable that
is not already reachable under one of these permissions alone.
For $q\geq 2$, selecting a vertex may not increase reachability
unless other vertices are selected as well.
This interaction fundamentally changes
the approximability of the problem: allowing just two waits per
witness already rules out any polylogarithmic approximation.
\begin{corollary}\label{cor:rbsc-approx}
For every $q\geq 2$ and every fixed $0<\varepsilon<1$,
approximating either $q$-\WTA{} or \WTA{} within a factor of
$O(2^{(\log n)^{1-\varepsilon}})$ is NP-hard, even on temporal
graphs with at most two edges per snapshot.
\end{corollary}
\begin{proof}
By Theorem~\ref{lem:rbsc-source}, it suffices to consider instances
of \RBSC{} in which every set contains exactly one blue and two
red elements.
For such instances, the reduction of Lemma~\ref{lem:rbsc-to-wta}
produces $n=O(|\mathcal F|)$ vertices and preserves the optimum
for both $q$-\WTA{} and \WTA{}.
For sufficiently large $|\mathcal F|$, we have
$(\log n)^{1-\varepsilon}
\leq(\log|\mathcal F|)^{1-\varepsilon/2}$.
The claimed approximation hardness thus follows from
Theorem~\ref{lem:rbsc-source}.
\end{proof}

\begin{figure}
    \centering
    \begin{tikzpicture}[wta figure, x=0.58cm, y=0.8cm]

        % (a) RBSC instance
        \node[anchor=east] at (-0.55,2.1) {\textbf{(a)}};

        \node at (3,2.1) {
            $F_1=\{\textcolor{ioBlue}{b_1},
            \textcolor{ioVermillion}{x_1,x_2}\}$
        };
        \node[wta selected set] at (7.5,2.1) {
            $F_2=\{\textcolor{ioBlue}{b_1},
            \textcolor{ioVermillion}{x_3}\}$
        };
        \node at (11,2.1) {
            $F_4=\{\textcolor{ioBlue}{b_1},
            \textcolor{ioVermillion}{x_1}\}$
        };
        \node[wta selected set] at (17,2.1) {
            $F_3=\{\textcolor{ioBlue}{b_2},
            \textcolor{ioVermillion}{x_2,x_3}\}$
        };

        % (b) Temporal graph
        \node[anchor=east] at (-0.55,0) {\textbf{(b)}};

        \node at (6,1) {Stage for \textcolor{ioBlue}{$b_1$}};
        \node at (17,1) {Stage for \textcolor{ioBlue}{$b_2$}};

        % First stage: entry and exit corridors
        \foreach \i in {0,...,12}{
            \ifnum\i=0
                \node[wta source] (u\i) at (\i,0) {};
            \else
                \node[wta vertex] (u\i) at (\i,0) {};
            \fi
            \ifnum\i<6
                \node[wta redundant] (v\i) at (\i,-2.2) {};
            \else
                \node[wta vertex] (v\i) at (\i,-2.2) {};
            \fi
        }

        \foreach \i in {1,...,12}{
            \pgfmathtruncatemacro{\j}{\i-1}
            \draw[wta edge] (u\j) -- (u\i);
            \draw[wta edge] (v\j) -- (v\i);
        }

        % Highlighted corridor segments
        \foreach \i in {1,...,6}{
            \pgfmathtruncatemacro{\j}{\i-1}
            \draw[wta move] (u\j) -- (u\i);
        }
        \foreach \i in {10,...,12}{
            \pgfmathtruncatemacro{\j}{\i-1}
            \draw[wta move] (v\j) -- (v\i);
        }

        % Time labels on representative corridor edges
        \foreach \i in {1,2,11,12}{
            \pgfmathtruncatemacro{\j}{\i-1}
            \path (u\j) -- node[wta time label] {$\i$} (u\i);
            \path (v\j) -- node[wta time label,below=1pt] {$\i$} (v\i);
        }

        \foreach \x in {3,7.5}{
            \node at (\x,.48) {$\cdots$};
            \node at (\x,-2.68) {$\cdots$};
        }

        \draw[wta gadget box] (.6,-.65) rectangle (5.4,-1.65);
        \node at (3,-1.86) {$F_1$};
        \draw[wta selected gadget] (6.6,-.65) rectangle (8.4,-1.65);
        \node at (7.5,-1.86) {$F_2$};
        \draw[wta gadget box] (9.6,-.65) rectangle (11.4,-1.65);
        \node at (10.5,-1.86) {$F_4$};

        % Corridor labels
        \node[above=1pt] at (u0.north) {$s$};
        \node[above=1pt] at (u6.north) {$u_6$};
        \node[above=1pt] at (u9.north) {$u_9$};
        \node[above=1pt] at (u12.north) {$u_{12}$};

        \node[below=1pt] at (v0.south) {$v_0$};
        \node[below=1pt] at (v6.south) {$v_6$};
        \node[below=1pt] at (v9.south) {$v_9$};
        \node[below=1pt] at (v12.south) {$w$};

        % F_1: unselected 2-wait gadget
        \node[wta red element,label=below:$x_1$] (f11) at (1,-1.1) {};
        \node[wta red element,label=below:$x_1$] (f12) at (2,-1.1) {};
        \node[wta private,label=below:$a_1$] (f13) at (3,-1.1) {};
        \node[wta red element,label=below:$x_2$] (f14) at (4,-1.1) {};
        \node[wta red element,label=below:$x_2$] (f15) at (5,-1.1) {};

        \draw[wta edge] (u0) --
            node[wta time label,xshift=3pt] {$1$} (f11);
        \draw[wta unused wait] (f11) --
            node[wta time label] {$2$} (f12);
        \draw[wta edge] (f12) --
            node[wta time label] {$3$} (f13);
        \draw[wta edge] (f13) --
            node[wta time label] {$4$} (f14);
        \draw[wta unused wait] (f14) --
            node[wta time label] {$5$} (f15);
        \draw[wta edge] (f15) --
            node[wta time label,xshift=3pt] {$6$} (v6);

        % F_2: selected 1-wait gadget
        \node[wta red element,label=below:$x_3$] (f21) at (7,-1.1) {};
        \node[wta red element,label=below:$x_3$] (f22) at (8,-1.1) {};

        \draw[wta move] (u6) --
            node[wta time label,xshift=3pt] {$7$} (f21);
        \draw[wta wait] (f21) --
            node[wta time label] {$8$} (f22);
        \draw[wta move] (f22) --
            node[wta time label,xshift=3pt] {$9$} (v9);

        % F_4: unselected 1-wait gadget
        \node[wta red element,label=below:$x_1$] (f41) at (10,-1.1) {};
        \node[wta red element,label=below:$x_1$] (f42) at (11,-1.1) {};

        \draw[wta edge] (u9) --
            node[wta time label,xshift=3pt] {$10$} (f41);
        \draw[wta unused wait] (f41) --
            node[wta time label] {$11$} (f42);
        \draw[wta edge] (f42) --
            node[wta time label,xshift=3pt] {$12$} (v12);

        % Separation between stages
        \draw[gray!50,densely dotted]
            (13,0.6) -- (13,-2.8);

        % Second stage: entry and exit corridors
        \begin{scope}[xshift=8.12cm]
            \foreach \i in {0,...,6}{
                \node[wta vertex] (U\i) at (\i,0) {};
                \ifnum\i=6
                    \node[wta target] (V\i) at (\i,-2.2) {};
                \else
                    \node[wta redundant] (V\i) at (\i,-2.2) {};
                \fi
            }

            \foreach \i in {1,...,6}{
                \pgfmathtruncatemacro{\j}{\i-1}
                \draw[wta edge] (U\j) -- (U\i);
                \draw[wta edge] (V\j) -- (V\i);
            }

            \foreach \i in {1,2,5,6}{
                \pgfmathtruncatemacro{\j}{\i-1}
                \pgfmathtruncatemacro{\t}{12+\i}
                \path (U\j) -- node[wta time label] {$\t$} (U\i);
                \path (V\j) -- node[wta time label,below=1pt] {$\t$} (V\i);
            }
            \node at (3,.48) {$\cdots$};
            \node at (3,-2.68) {$\cdots$};
            \draw[wta selected gadget] (.6,-.65) rectangle (5.4,-1.65);
            \node at (3,-1.86) {$F_3$};

            \node[above=1pt] at (U0.north) {$w$};
            \node[above=1pt] at (U6.north) {$u_6$};
            \node[below=1pt] at (V0.south) {$v_0$};
            \node[below=1pt] at (V6.south) {$z$};

            % F_3: selected 2-wait gadget
            \node[wta red element,label=below:$x_2$] (f31) at (1,-1.1) {};
            \node[wta red element,label=below:$x_2$] (f32) at (2,-1.1) {};
            \node[wta private,label=below:$a_2$] (f33) at (3,-1.1) {};
            \node[wta red element,label=below:$x_3$] (f34) at (4,-1.1) {};
            \node[wta red element,label=below:$x_3$] (f35) at (5,-1.1) {};

            \draw[wta move] (U0) --
                node[wta time label,xshift=3pt] {$13$} (f31);
            \draw[wta wait] (f31) --
                node[wta time label] {$14$} (f32);
            \draw[wta move] (f32) --
                node[wta time label] {$15$} (f33);
            \draw[wta move] (f33) --
                node[wta time label] {$16$} (f34);
            \draw[wta wait] (f34) --
                node[wta time label] {$17$} (f35);
            \draw[wta move] (f35) --
                node[wta time label,xshift=3pt] {$18$} (V6);
        \end{scope}

    \end{tikzpicture}
\caption{Reduction from $\RBSC_{1,\leq 2}$ to single-target \WTA{}.
    (a) An instance with three red elements, two blue elements,
    and four sets, where $F_2$ and $F_3$ form an optimal cover.
    (b) The resulting temporal graph.
    The upper and lower rows of each stage are its entry and exit
    corridors, respectively, with $w$ connecting the two stages.
    Red waiting vertices represent red elements, white vertices are private,
    and the purple vertex $z$ is the unique target.
    Solid edges represent edge appearances and dashed segments
    represent waits. Edge labels indicate time steps, with some
    omitted.
    Rectangles enclose the set gadgets, with thick borders for the
    selected sets $F_2$ and $F_3$.
    The highlighted walk witnesses $z$ under the optimal assignment
    $A=\{x_2,x_3\}$.
    Gray vertices are redundant but retained for ease of presentation.}
    \label{fig:singletarget}
\end{figure}
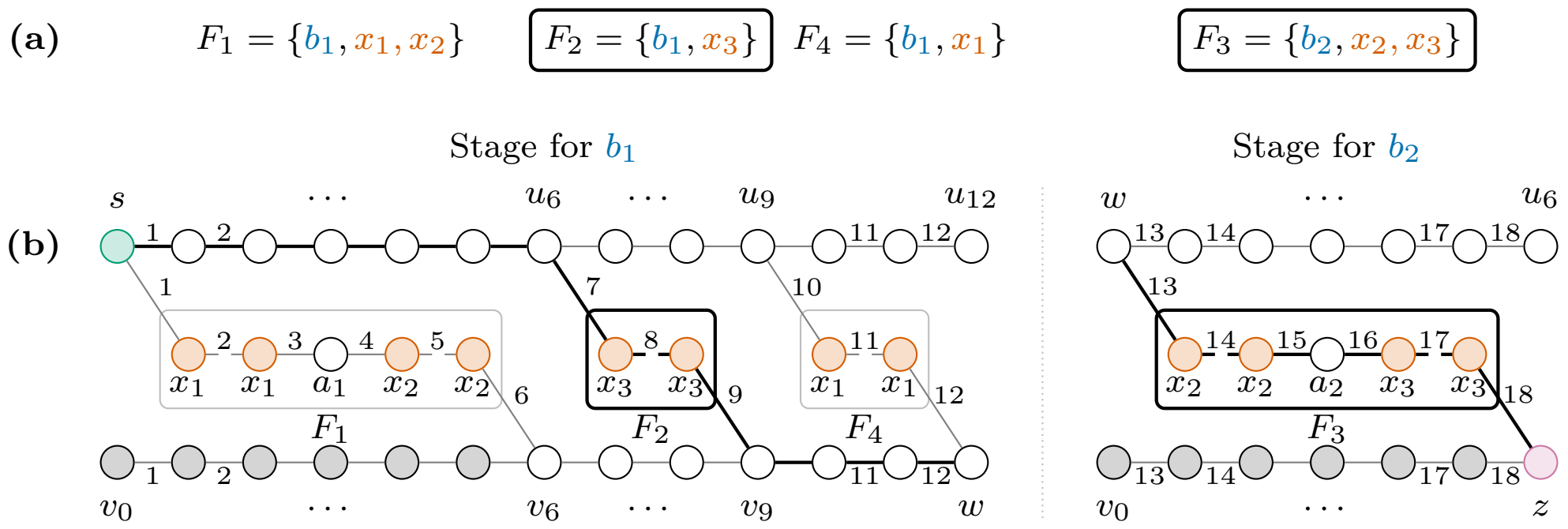

So far, our hardness constructions rely on reaching multiple targets.
We next show that the computational and approximation hardness persists
even for a single target. To this end, we adapt the reduction from
\RBSC{} by enforcing the covering requirements of all blue elements
sequentially within a single witness.
Let $(R,B,\mathcal{F})$ be an instance of $\RBSC_{1,\leq 2}$.
For every blue element $b\in B$, we introduce a block of snapshots,
which we call a stage.
Each stage consists of two parallel corridors, an entry corridor and
an exit corridor.
For every set $F\in\mathcal{F}$ with $b\in F$, we introduce a waiting
gadget connecting the entry corridor to the exit corridor, with
its waiting vertices representing the red elements in $F\cap R$.
To traverse a stage, a witness must switch from the entry corridor to
the exit corridor through one of these gadgets, thereby covering $b$.
We concatenate the stages by using the last vertex of the exit corridor
of each stage as the first vertex of the entry corridor of the next
stage.
The source and the unique target are the first vertex of the first
entry corridor and the last vertex of the final exit corridor,
respectively.
Thus, reaching the target requires covering every blue element in $B$,
while waiting vertices representing the same red element in $R$ are
shared across all stages.
See Figure~\ref{fig:singletarget} for a visualization of the
construction.
\conference{The full proof is deferred to Appendix~\ref{app:hardness-single-target}.}

\begin{restatable}{theorem}{singleTargetHardness}\label{thm:single-rbsc}
Single-target \WTA{} is NP-complete and W[2]-hard parameterized by $B$.
Approximation within a factor of
$O(2^{(\log n)^{1-\varepsilon}})$ is NP-hard for every fixed
$0<\varepsilon<1$.
Hardness persists
if every snapshot contains at most
three edges or if every snapshot is connected.
\end{restatable}
\newcommand{\singleTargetHardnessProof}{%
\begin{proof}
Let $(\mathcal R,\mathcal B,\mathcal F)$ be an instance of $\RBSC_{1,\leq 2}$.
By the preprocessing in the proof of Lemma~\ref{lem:rbsc-to-wta},
we may assume that the blue universe is non-empty, every element occurs
in at least one set, and every set contains one or two red elements.
We construct the temporal graph \tg{} in stages.
See Figure~\ref{fig:singletarget} for
a visualization of the upcoming description.
First, introduce a vertex for every red element.
For a blue element $b$, let $\mathcal F_b\coloneq\{F\in\mathcal F:b\in F\}$.
For this proof, we define a \emph{stage} for each blue element $b$
as a block of length
$\ell_b\coloneq 3\sum_{F\in\mathcal F_b}|F\cap\mathcal R|$.
Within this stage, we construct two corridors
$u_0,\ldots,u_{\ell_b}$ and $v_0,\ldots,v_{\ell_b}$, which we call the
\emph{entry corridor} and \emph{exit corridor}, respectively.
Here, the indices denote relative times within the stage.
Intuitively, a witness must enter the stage at $u_0$ and leave
it at $v_{\ell_b}$.
To switch from the entry corridor to the exit corridor,
the witness must
traverse a waiting gadget that corresponds to some set
$F\in\mathcal F_b$, which requires all red vertices of $F$ to
belong to the waiting assignment.
Traversing the stage thus corresponds to covering the blue
element $b$.
We partition the stage into consecutive blocks, one for every set in
$\mathcal F_b$, in an arbitrary order.
For a set $F=\{b,x_1,\ldots,x_d\}$ whose block starts after relative
time $t$, we construct a $d$-wait gadget with entry vertex $u_t$,
exit vertex $v_{t+3d}$, and waiting vertices $x_1,\ldots,x_d$.
The red vertices are shared across all stages, whereas the corridors
and the private vertices of the gadgets are constructed using
new vertices.
The part of the exit corridor preceding the exit of the first gadget
and the part of the entry corridor following the entry of the last
gadget are unnecessary for reaching the target (grey vertices in Figure~\ref{fig:singletarget}),
but we retain them
for simplicity of presentation.
We concatenate the stages in time by identifying the last vertex
of the exit corridor of each stage with the first vertex of the
entry corridor of the next stage.
The entry vertex of the first stage is the source $s$, and the exit
vertex of the final stage is the unique target $z$.

Consider a stage corresponding to a blue element $b$.
A witness reaching its exit at relative time $\ell_b$ must enter
the exit corridor through a $d$-wait gadget, since its vertices
cannot be reached before their designated arrival times and its
first vertex $v_0$ is unreachable at the beginning of the stage.
By Observation~\ref{lem:waiting-block}, the witness must traverse
the entire gadget, waiting at every red vertex of the corresponding
set.
Reaching the entry vertex $u_t$ of the gadget at relative time $t$
requires following the entry corridor from the beginning of the stage.
Conversely, if all red vertices of some set in $\mathcal F_b$ are
selected, a witness reaching the beginning of the stage can follow
the entry corridor, traverse the corresponding gadget, and follow
the exit corridor to the end of the stage.
Applying this argument to every stage, we obtain
\[
    z\in R(A)\iff
    \forall b\in\mathcal B\ \exists F\in\mathcal F_b:
    F\cap\mathcal R\subseteq A.
\]
Consequently, the reduction preserves the optimum.
Every snapshot contains two corridor edges and at most one edge of
a $d$-wait gadget, and the number of vertices and snapshots is
$O(|\mathcal F|)$ after removing unused red elements.
The approximation hardness follows from Theorem~\ref{lem:rbsc-source}.
For W[2]-hardness (and NP-hardness), encode \textsc{Set Cover} as an instance of
$\RBSC_{1,\leq 1}$ with one red element per set and one blue element
per universe element, introducing one red--blue pair for every
incidence.
W[2]-hardness follows from
Theorem~\ref{lem:setcover-source}.

To obtain connected snapshots, we modify \tg{} by adding
vertices and edges to snapshots as follows.
Introduce a new vertex $c$ and, for every original vertex
$u$ and every $t'\in[L]$, a path
    $u,a_{u,t',1},\ldots,a_{u,t',L},c$,
whose internal vertices are new and pairwise distinct across all paths.
The first edge of each path appears only at time $t'$, while its remaining
edges appear in every snapshot.
Thus, in every snapshot, every original vertex is connected to $c$
through one of its paths, and every new vertex is connected to $c$.
Consequently, every snapshot is connected.
A walk leaving the original graph cannot return along the edge it used
to leave, since that edge appears only once.
Returning to the original graph through any other path requires
first reaching $c$, which takes more steps than remain in the lifetime.
Thus, no witness to the original target can leave the original graph,
and the construction preserves the optimum.
Since the number of vertices increases only polynomially, the
approximation hardness is retained, as in the proof of
Corollary~\ref{cor:rbsc-approx}.
\end{proof}%
}
\journal{\singleTargetHardnessProof}

\section{Trees and Repeated Edges}\label{sec:trees}

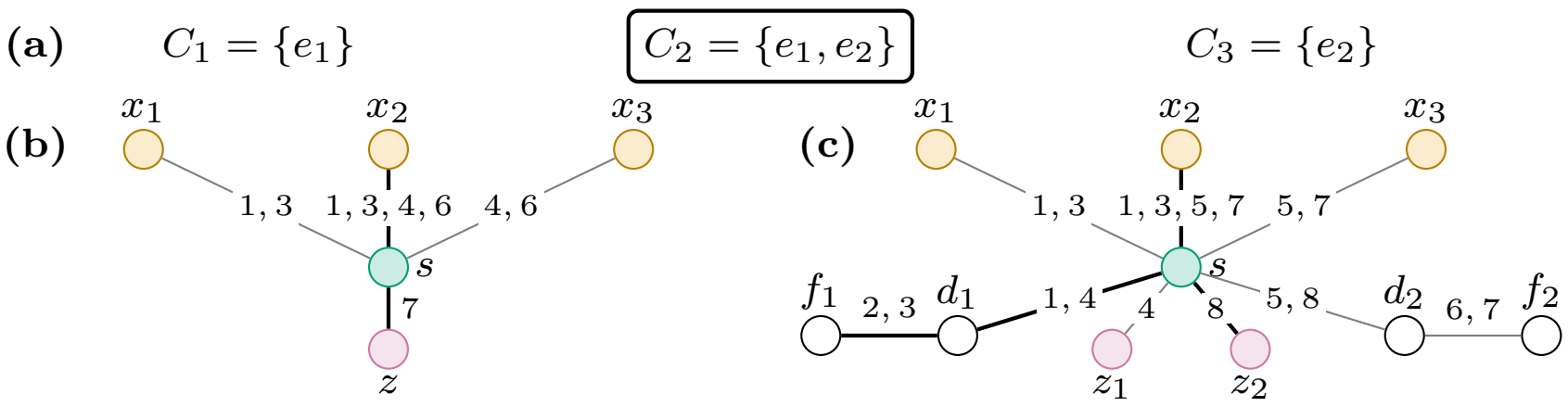
\begin{figure}
    \centering
    \begin{tikzpicture}[wta figure, x=1cm, y=.73cm]
        \node at (-2.45,2.1) {\textbf{(a)}};
        \node at (-.9,2.1) {$C_1=\{e_1\}$};
        \node[wta selected set] at (2.65,2.1) {$C_2=\{e_1,e_2\}$};
        \node at (6.2,2.1) {$C_3=\{e_2\}$};

        % The same set vertices occur in both footprints.
        \foreach \panel/\offset/\first/\both/\second in
            {b/0/{1,3}/{1,3,4,6}/{4,6},c/5.5/{1,3}/{1,3,5,7}/{5,7}}{
            \begin{scope}[xshift=\offset cm]
                \node at (-2.45,1.15) {\textbf{(\panel)}};
                \node[wta source,label=right:$s$] (s\panel) at (0,0) {};
                \foreach \i/\x in {1/-1.7,2/0,3/1.7}{
                    \node[wta waiting,label=above:$x_{\i}$] (x\panel\i) at (\x,1.12) {};
                }
                \draw[wta edge] (s\panel) -- node[wta edge times] {$\first$} (x\panel1);
                \draw[wta move] (s\panel) -- node[wta edge times] {$\both$} (x\panel2);
                \draw[wta edge] (s\panel) -- node[wta edge times] {$\second$} (x\panel3);
            \end{scope}
        }
        \node[wta target,label=below:$z$] (z) at (0,-.78) {};
        \draw[wta move] (sb) -- node[wta edge times,right=1pt] {$7$} (z);

        \begin{scope}[xshift=5.5cm]
            \foreach \j/\outer/\tip/\inner/\start/\middle/\last/\branch/\leaf in
                {1/-1.55/-2.5/-.48/1/{2,3}/4/wta move/wta edge,
                 2/1.55/2.5/.48/5/{6,7}/8/wta edge/wta move}{
                \node[wta target,label=below:$z_{\j}$] (z\j) at (\inner,-.78) {};
                \node[wta private,label=above:$d_{\j}$] (d\j) at (\outer,-.65) {};
                \node[wta private,label=above:$f_{\j}$] (f\j) at (\tip,-.65) {};
                \draw[\leaf] (sc) -- node[wta edge times] {$\last$} (z\j);
                \draw[\branch] (sc) -- node[wta edge times] {$\start,\last$} (d\j);
                \draw[\branch] (d\j) -- node[wta edge times,above=1pt] {$\middle$} (f\j);
            }
        \end{scope}
    \end{tikzpicture}
    \caption{(a) A \textsc{Set Cover} instance with optimal cover $\{C_2\}$.
        The corresponding waiting assignment is $\{x_2\}$. Edge labels give
        all appearance times. (b) On the star, the witness for $z$ waits at
        $x_2$ at times 2 and 5, returning to $s$ after each wait.
        (c) On the radius-two tree, the witness for $z_2$ follows
        $s,d_1,f_1,d_1,s$ and then $s,x_2,x_2,s,z_2$, waiting only at time 6.
        Bold edges are traversed by the indicated witness in each footprint.}
    \label{fig:setcover-radius-two}
\end{figure}

We strengthen the preceding hardness results by restricting the
footprint to a tree. For unrestricted \WTA{}, hardness persists on
stars with a single target, while for $1$-\WTA{}, trees of radius
two suffice.
Both reductions are from \textsc{Set Cover} and follow the same idea.
Let $(U,\mathcal{C})$ be an instance of \textsc{Set Cover}.
For every set $C_i\in\mathcal{C}$, we introduce a waiting vertex $x_i$,
and for every element $e_j\in U$, we introduce a block of snapshots.
Within the block corresponding to $e_j$, we introduce a $1$-wait
gadget from the source back to itself through $x_i$ for every set
$C_i\in\mathcal{C}$ with $e_j\in C_i$.
For stars, the middle snapshot of each block is edgeless, forcing a
witness to traverse one waiting gadget per block.
We introduce a single target adjacent to the source only in the
final snapshot, so that a witness to this target must satisfy all
covering requirements and may repeatedly wait at the same vertex
$x_i$.
See Figure~\ref{fig:setcover-radius-two}(b) for a visualization of
this construction.
For $1$-\WTA{}, we instead introduce a separate target $z_j$ for
every element $e_j\in U$.
Intuitively, a witness for $z_j$ should simply wait at the source
until the block corresponding to $e_j$ begins, traverse a waiting
gadget representing a set $C_i$ with $e_j\in C_i$, and then move
to $z_j$.
Since waiting at the source indefinitely is not permitted, we
introduce short detours along paths of length two that allow a
witness to return to the source at the end of each preceding block
without performing any waits.
In this way, a witness can effectively wait at the source until
its desired block begins and use its single permitted wait to
satisfy the covering requirement for $e_j$.
See Figure~\ref{fig:setcover-radius-two}(c) for a visualization of
this construction.
\conference{The full proof is deferred to Appendix~\ref{app:hardness-trees}.}

\begin{restatable}{theorem}{treeHardness}\label{thm:star}\label{thm:treehard}
The following restrictions of \WTA{} are NP-complete and W[2]-hard
parameterized by $B$:
\begin{enumerate}
    \item Single-target and all-target \WTA{} on stars with the source
    at the centre.
    \item All-target $1$-\WTA{} on trees of radius two.
\end{enumerate}
Both restrictions admit optimum-preserving reductions from
\textsc{Set Cover}.
Moreover, both remain NP-complete and APX-hard even if every edge
appears at most six times and every snapshot contains at most two
edges in the first case and three in the second case.
\end{restatable}
\newcommand{\treeHardnessProof}{%
\begin{proof}
Let $(U,\mathcal C)$ be a \textsc{Set Cover} instance with
$U=\{e_1,\ldots,e_k\}$ and $\mathcal C=\{C_1,\ldots,C_m\}$,
where every element occurs in at least one set and every set is
non-empty. We give two constructions. In each, let \tg{} denote the
resulting temporal graph. Its footprint is a star in the first
construction and a tree of radius two in the second.
In both constructions, we introduce a source $s$ and a vertex $x_i$
for each set $C_i$. Each element $e_j$ corresponds to a block
$\tg[t_j,\ell]$, where $t_j=(j-1)\ell$ and $\ell=3$ for
stars and $\ell=4$ for trees of radius two.
For every $e_j\in C_i$, we construct a $1$-wait gadget with entry
and exit vertex $s$ and waiting vertex $x_i$ within
$\tg[t_j,3]$.

\noindent\emph{Stars.}
We introduce a vertex $z$ (the target) and the edge $\{s,z\}$ at time
$3k+1$. The resulting footprint is a star centred at $s$.
Figure~\ref{fig:setcover-radius-two}(a,b) shows the construction for
a two-element universe.
Since the middle snapshot of each block has no edges, every witness
for $z$ must traverse one $1$-wait gadget per block, returning to
$s$ at the end of each block.
By Observation~\ref{lem:waiting-block},
    $z\in R(A)\iff\bigcup_{i:x_i\in A}C_i=U$.
Moreover, if $z$ is reachable, every $x_i$ is reachable by following
a witness for $z$ to the beginning of a block corresponding to an
element of $C_i$ and then moving to $x_i$.
Thus, the single-target and all-target optima coincide.

\noindent\emph{Trees of radius two.}
For every element $e_j$, we introduce three new vertices $z_j,d_j,f_j$
and the following edges:
\begin{align*}
    &\{s,d_j\}   &&\text{at times }t_j+1,t_j+4,\\
    &\{d_j,f_j\} &&\text{at times }t_j+2,t_j+3,\\
    &\{s,z_j\}   &&\text{at time }t_j+4.
\end{align*}
These vertices are isolated outside their corresponding block.
The resulting footprint is a tree of radius two.
The walk $s,d_j,f_j,d_j,s$ traverses the block without waiting.
Thus, every block can be entered without waiting, and all
vertices except the $z_j$ are reachable under the empty assignment.
Figure~\ref{fig:setcover-radius-two}(c) shows how a witness reaches
$z_2$ by passing through the first block without waiting.

A witness for $z_j$ must traverse $\{s,z_j\}$ at time $t_j+4$.
Since no edge is incident with $s$ at time $t_j+2$, the witness
cannot wait at $s$ at time $t_j+3$ and must instead traverse the
last edge of a $1$-wait gadget.
Conversely, traversing such a gadget after passing through the
preceding blocks without waiting yields a witness for $z_j$
containing exactly one wait.
By Observation~\ref{lem:waiting-block},
\[
    z_j\in R(A)\iff z_j\in R_1(A)\iff
    \exists i\in[m]:x_i\in A\land e_j\in C_i.
\]

\noindent\emph{Hardness.} In both constructions, selecting the vertices corresponding to a
set cover gives us a feasible assignment of the same size, while
the sets corresponding to selected vertices $x_i$ from
a feasible assignment produce a set cover of at most that size.
NP-completeness and W[2]-hardness follow from
Theorem~\ref{lem:setcover-source}.
For \textsc{Set Cover} instances in which every set contains exactly
three elements and every element belongs to exactly two sets,
each edge $\{s,x_i\}$ appears exactly six times, and all other
edges appear at most twice.
Every snapshot contains at most two edges in the star construction
and three in the radius-two construction.
The APX-hardness follows from Theorem~\ref{lem:setcover-source}.
\end{proof}%
}
\journal{\treeHardnessProof}

The preceding constructions rely on repeated edge appearances.
On tree footprints, bounding the number of edges appearing more
than once yields fixed-parameter tractability.
The key observation is that for vertices incident only with edges
appearing once, the required waiting permissions are determined
by the appearance times of the edges on the paths to the targets.
Thus, we only need to enumerate waiting permissions for endpoints
of repeated edges.
\begin{theorem}\label{thm:duplicates}\label{thm:tree}
Let $r$ be the number of edges appearing more than once in a temporal
graph whose footprint is a tree. An optimal waiting assignment for an
arbitrary target set can be computed in time $O(4^r(n+L+M))$.
If every edge appears exactly once, an optimal assignment can be
computed in $O(n+L)$ time.
\end{theorem}
\begin{proof}
Let $(\tg,s,Z)$ be the input instance and $G$ its footprint (a tree).
Let $X$ be the set of endpoints of edges appearing more than once in \tg{},
so $|X|\leq 2r$.
Root $G$ at $s$ and let $S$ be the subtree formed by the union of the
paths from $s$ to the vertices in $Z$.
For an edge $e$ appearing exactly once, let $\tau(e)$ denote its
appearance time.
For every vertex $u\notin X$, a witness cannot leave $u$ and return
to it, since this would require traversing an incident edge twice.
Moreover, its arrival time at $u$ is fixed to
$a(u)\coloneq\tau(\{p(u),u\})$, where $p(u)$ denotes the parent of
$u$, and we set $a(s)\coloneq 0$.
For every child $v$ of $u$ contained in $S$, a witness for a target
in the subtree rooted at $v$ must traverse $\{u,v\}$ at time
$\tau(\{u,v\})$.
Since at most one consecutive wait is allowed, we must have
$\tau(\{u,v\})-a(u)\in\{1,2\}$.
Otherwise, the instance is infeasible.
If the difference is two, every feasible assignment must contain $u$.
Let $F$ be the set of all vertices forced in this way.
Conversely, whenever a first-arrival witness for a target waits at
some $u\notin X$, its next move must be to a child $v$ of $u$ in $S$,
since the witness cannot traverse $\{u,v\}$ again.
Thus, $\tau(\{u,v\})-a(u)=2$ and $u\in F$.
Consequently, every feasible assignment $A$ can be replaced by
$F\cup(A\cap X)$ without increasing its size or losing feasibility.
It thus suffices to enumerate all $Y\subseteq X$ and return
a smallest feasible assignment of the form $F\cup Y$.
Computing $S$, $X$, and $F$ takes $O(n+L+M)$ time.
There are at most $2^{|X|}\leq 4^r$ candidate assignments, each
verifiable in $O(n+L+M)$ time
(Lemma~\ref{lem:assignment-verification}).
This yields the claimed running time, which for $r=0$ simplifies
to $O(n+L)$ since $M=n-1$.
\end{proof}
\section{Temporal Parameters}\label{sec:widths}
\smallpar{Temporal Neighbourhood Diversity}
Let $(\tg,s,Z)$ be a \WTA{} instance on vertex set $V$. The temporal
neighbourhood diversity $d$ of \tg{} is the minimum number of classes
in a partition of $V$ into temporal-twin classes.
We present an algorithm for \WTA{} parameterized by $d$.
The key observation is that, after separating the source into its
own class, for any waiting assignment, either all vertices of a
class are reachable or none are.
Moreover, we show that selecting at most two vertices per class
suffices to preserve this reachability.
The two selected vertices allow a witness to simulate moves within
the class by alternating between them, while preserving all waits.
Since vertices within a class are interchangeable, we only need to
decide how many vertices to select from each class, rather than which
ones. Thus, it suffices to consider at most three choices per class,
independently of its size, and verify each resulting waiting assignment
in polynomial time.
\begin{theorem}\label{thm:tnd}
On temporal graphs of temporal neighbourhood diversity $d$, an optimal
waiting assignment for an arbitrary target set can be computed in time
$O(Ln^3+3^{d+1}(n+L+M))$.
\end{theorem}
\begin{proof}
Compute a partition of $V$ into $d$ temporal-twin classes of \tg{}.
We separate $s$ into a singleton class, resulting in at most $d+1$
classes. We refer to the singleton class $\{s\}$ as the
\emph{source class} and all other classes as \emph{non-source classes}.

\noindent\emph{Claim 1.}
For any waiting assignment $A$ and any non-source class $C$, either
$C\subseteq R(A)$ or $C\cap R(A)=\varnothing$. Moreover, every vertex
$u\in C\cap R(A)$ admits a witness under $A$ that enters $C$ only
in its last step.

To see this, suppose that some vertex $u\in C$ is reachable under $A$.
Consider a witness $W_u$ for $u$ under $A$ and let $W'_u$ be its initial
sequence of steps up to and including the first move to a vertex of $C$.
By the twin property, for every vertex $v\in C$, we obtain a witness
$W_v$ for $v$ under $A$ by modifying the last move of $W'_u$ to end at
$v$. Thus, every vertex of $C$ is reachable under $A$ and admits a
witness that enters $C$ only in its last step.

\noindent\emph{Claim 2.}
There exists an optimal waiting assignment selecting at most two
vertices per class.

Consider a waiting assignment $A$ selecting at least three vertices in
a non-source class $C$, and obtain $A'$ by retaining only two selected
vertices $u,v$ in $C$.
By Claim~1, for every $z\in R(A)\setminus\{s\}$, there exists a witness
$W_z$ under $A$ entering the class containing $z$ only in its last step.
If $z\in C$, then $W_z$ is also admissible under $A'$.
Otherwise, we obtain a modified witness $W'_z$ by entering $C$ at $u$
whenever $W_z$ enters $C$, alternating between $u$ and $v$ on moves
within $C$, and waiting at the currently occupied vertex on waits.
All other vertex positions and the times and types of all steps remain
unchanged.
By the twin property, all moves remain valid, and since $u,v\in A'$,
all waits remain admissible.
Hence, $R(A')=R(A)$, and repeatedly applying this argument proves Claim~2.

\noindent\emph{Computation.}
Every permutation within a non-source temporal-twin class is an
automorphism of every snapshot.
Together with Claim~1, this implies that feasibility depends only on
the number of selected vertices per class, not on their identities.
By Claim~2, we can therefore fix at most two representatives per class
and enumerate the at most $3^{d+1}$ assignments selecting zero, one,
or two of them, returning a smallest feasible assignment.
By Lemma~\ref{lem:assignment-verification}, verifying each assignment
takes $O(n+L+M)$ time.
Since a minimum partition into temporal-twin classes can be computed
in $O(Ln^3)$ time~\cite[Proposition~10]{EnrightHLM24}, the total running time
is $O(Ln^3+3^{d+1}(n+L+M))$.
\end{proof}

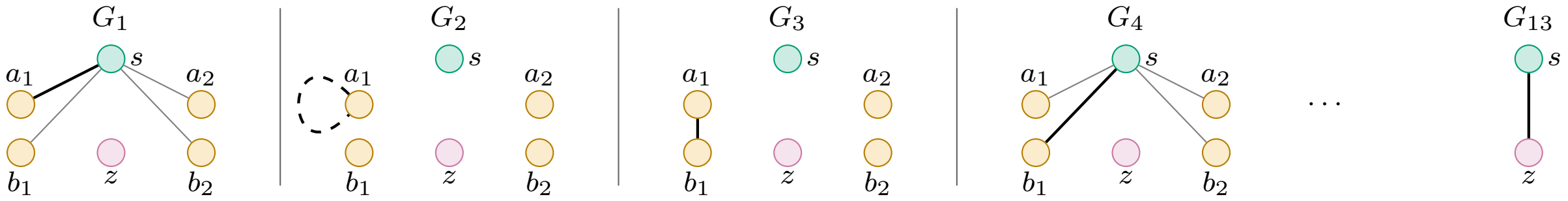
\begin{figure}
    \centering
    \begin{tikzpicture}[wta figure, x=.01\linewidth, y=0.5cm]
        \foreach \x in {10.5,31.5,52.5}{
            \draw[black!60, thin] (\x,-.65) -- (\x,2.85);
        }
        \foreach \k in {1,...,4}{
            \begin{scope}[shift={({21*(\k-1)},0)}]
                \node at (0,2.65) {$G_{\k}$};
                \node[wta source,label=right:$s$] (s\k) at (0,1.85) {};
                \node[wta waiting,label=above:$a_1$] (a\k1) at (-5.6,.95) {};
                \node[wta waiting,label=above:$a_2$] (a\k2) at ( 5.6,.95) {};
                \node[wta waiting,label=below:$b_1$] (b\k1) at (-5.6,0) {};
                \node[wta waiting,label=below:$b_2$] (b\k2) at ( 5.6,0) {};
                \node[wta target,label=below:$z$] (z\k) at (0,0) {};
            \end{scope}
        }
        \foreach \k in {1,4}{
            \foreach \i in {1,2}{
                \draw[wta edge] (s\k) -- (a\k\i);
                \draw[wta edge] (s\k) -- (b\k\i);
            }
        }

        % Witness through the block for e_1
        \draw[wta move] (s1) -- (a11);
        \draw[wta wait] (a21.135) to[out=135,in=225,looseness=12] (a21.225);
        \draw[wta move] (a31) -- (b31);
        \draw[wta move] (b41) -- (s4);

        % Omitted blocks for e_2 and e_3
        \node at (75.5,.95) {$\cdots$};

        % Final snapshot
        \begin{scope}[shift={(88,0)}]
            \node at (0,2.65) {$G_{13}$};
            \node[wta source,label=right:$s$] (sf) at (0,1.85) {};
            \node[wta target,label=below:$z$] (zf) at (0,0) {};
            \draw[wta move] (sf) -- (zf);
        \end{scope}
    \end{tikzpicture}
\caption{The modular-width construction for a \textsc{Set Cover}
instance with universe $U=\{e_1,e_2,e_3\}$ and sets
$C_1=\{e_1,e_2\}$ and $C_2=\{e_2,e_3\}$.
Each set $C_i$ is represented by a pair of vertices $a_i,b_i$.
The four snapshots of the block for $e_1$ are shown.
Since $e_1\in C_1\setminus C_2$, only the pair $\{a_1,b_1\}$
is connected by an edge in the third snapshot.
Bold edges mark the moves of a witness, and the dashed loop marks
its wait at $a_1$.
Blocks for $e_2$ and $e_3$ are omitted.
After traversing these blocks, the witness finally moves from $s$
to $z$ in snapshot $G_{13}$.
Isolated vertices are omitted from $G_{13}$.}
    \label{fig:modular-width}
\end{figure}

\smallpar{Temporal Modular-Width and Cliquewidth}
In contrast to temporal neighbourhood diversity, bounding temporal
modular-width or temporal cliquewidth is not sufficient for obtaining
tractability. We show this by another reduction from \textsc{Set Cover},
following essentially the same idea as in the reduction for stars.
However, instead of representing each set by a single waiting vertex,
we represent it by a pair of vertices.
Each element of the universe corresponds to a block of four snapshots.
In the first and fourth snapshots of each block, the source $s$ is
adjacent to all vertices representing sets.
The second snapshot is edgeless, forcing a wait, while the third
snapshot contains an edge between the two vertices of each pair
whose corresponding set contains the element.
Thus, a witness traversing a block from $s$ back to $s$ must wait
at one of the vertices of a pair representing a set containing
the corresponding element.
As in the reduction for stars, we introduce a single target $z$
adjacent to $s$ only in the final snapshot, enforcing all covering
requirements within a single witness.
The key property of this construction is that the two vertices
representing each set form a temporal module, as does any union
of such pairs.
By this we can recursively partition the vertices into temporal
modules using at most three modules per decomposition step.
As the temporal cliquewidth is upper-bounded by the temporal
modular-width, this solves both variants at once.
See Figure~\ref{fig:modular-width} for a visualization.
\conference{The full proof is deferred to Appendix~\ref{app:hardness-width}.}
\begin{restatable}{theorem}{modularWidthHardness}\label{thm:tmwhard}
Single-target and all-target \WTA{} are NP-complete and W[2]-hard
parameterized by $B$, even on temporal graphs of temporal modular-width
and temporal cliquewidth at most three.
\end{restatable}
\newcommand{\modularWidthHardnessProof}{%
\begin{proof}
Let $(U,\mathcal C)$ be a \textsc{Set Cover} instance with
$U=\{e_1,\ldots,e_k\}$ and $\mathcal C=\{C_1,\ldots,C_m\}$.
We construct a temporal graph $\deftg$ of lifetime $L=4k+1$.
Its vertex set $V$ consists of the source $s$, a target vertex $z$,
and a pair of vertices $a_i,b_i$ for every set $C_i$. Let
$\Gamma\coloneq\{\{s,a_i\},\{s,b_i\}:i\in[m]\}$.
For every element $e_j\in U$, let $t_j=4(j-1)$ and construct a block
$\tg[t_j,4]$ with the following edge sets:
\begin{align*}
    E_{t_j+1}=E_{t_j+4}&=\Gamma,\\
    E_{t_j+2}&=\varnothing,\\
    E_{t_j+3}&=\{\{a_i,b_i\}:e_j\in C_i\}.
\end{align*}
Finally, let $E_{4k+1}=\{\{s,z\}\}$.
See Figure~\ref{fig:modular-width} for an example.
Every vertex except $z$ is reachable under the empty assignment,
so the single-target and all-target optima are the same.
Consider a waiting assignment $A$ and a witness $W_z$ for $z$ under $A$.
Since $\{s,z\}$ appears only at time $4k+1$, $W_z$ must be at $s$
at the end of the last block.
We consider the blocks in reverse order.
Suppose that $W_z$ is at $s$ at the end of block $\tg[t_j,4]$.
In the fourth step of the block, $W_z$ cannot wait at $s$, since the
third snapshot contains no edge incident with $s$.
Thus, $W_z$ must move from some vertex $a_i$ or $b_i$ to $s$.
As the empty second snapshot forces a wait, the third step must
traverse an edge $\{a_i,b_i\}$ with $e_j\in C_i$.
Similarly, the first step must be a move from $s$ to $a_i$ or $b_i$.
Consequently, $W_z$ traverses the block with vertex sequence
$s,a_i,a_i,b_i,s$ or $s,b_i,b_i,a_i,s$, where the vertex at which
it waits belongs to $A$.
In particular, $W_z$ is also at $s$ at the beginning of the block.
Iteratively applying this argument to every block shows that such a witness
exists only if, for every $e_j\in U$, there is a set $C_i$ that contains
$e_j$ with $A\cap\{a_i,b_i\}\neq\varnothing$.
Conversely, if this condition holds, we can traverse every block
as descibred
and finally move from $s$ to $z$.
Consequently,
\[
    z\in R(A)\iff
    \bigcup_{i:A\cap\{a_i,b_i\}\neq\varnothing}C_i=U.
\]
Given a set cover $\mathcal C'\subseteq\mathcal C$, selecting
$A=\{a_i:C_i\in\mathcal C'\}$ yields a feasible waiting assignment
of the same cost.
Conversely, given a feasible waiting assignment $A$, selecting
$\mathcal C'=\{C_i:A\cap\{a_i,b_i\}\neq\varnothing\}$ yields a set
cover of size at most $|A|$.
The hardness results follow from Theorem~\ref{lem:setcover-source}.

We construct a temporal modular decomposition of \tg{} of width at most three.
For every $i\in[m]$, let $P_i\coloneq\{a_i,b_i\}$ and define
$Q_i\coloneq\bigcup_{h=1}^i P_h$.
Every $P_i$ is a temporal module, since $a_i$ and $b_i$ have
the same neighbours outside $P_i$ in every snapshot.
Moreover, every $Q_i$ is a temporal module, since there are no
edges between distinct pairs and $s$ is adjacent to either all
or none of the vertices of $Q_i$ in every snapshot.
We first partition $V$ into the three temporal modules
$\{s\}$, $\{z\}$, and $Q_m$.
For every $i=m,\ldots,2$, we then partition $Q_i$ into the two
temporal modules $Q_{i-1}$ and $P_i$.
Finally, we partition every $P_i$ into the two singleton modules
$\{a_i\}$ and $\{b_i\}$.
Since every decomposition step partitions a temporal module into
at most three temporal modules, the temporal modular-width is at
most three.
As temporal cliquewidth is upper-bounded by temporal
modular-width~\cite{EnrightHLM24}, both width parameters are at most three.
\end{proof}%
}
\journal{\modularWidthHardnessProof}

\smallpar{Vertex-Interval-Membership Width}
In the following, let $(\tg,s,Z)$ be a \WTA{} instance with
$\deftg$ and vertex set $V$; we denote with $E_t$ the
sets of edges of snapshot $G_t$. 
Let $(F_1,\ldots,F_L)$ be a VIM decomposition of \tg{},
where $F_t$ contains the vertices whose active interval
contains $t$. Its width is $\omega=\max_{t\in[L]}|F_t|$.
We process these bags chronologically using dynamic programming.
Once the active interval of a vertex has ended, it cannot participate
in any future edge traversal, and we no longer need to remember its
waiting permission or reachability state.
For vertices in the current bag, however, it is not sufficient to
remember whether they have been reached at any previous time step.
We also need to know whether they are reachable at the current time
and whether a witness reaching them at that time ends with a move
or a wait.
Together with the waiting permissions, this information suffices
to determine reachability in the subsequent snapshots.
We use standard terminology from dynamic programming over graph
decompositions, referring to the addition and removal of vertices
from the current bag as introducing and forgetting vertices,
respectively.
\begin{theorem}\label{thm:vimdp}
On temporal graphs of vertex-interval-membership width $\omega$, an
optimal waiting assignment for an arbitrary target set can be computed
in $O(8^\omega(n+L+M))$ time.
\end{theorem}
\begin{proof}
We include $s$ in every bag $F_t$,
so each bag has size at most $\omega+1$. We discard
all other isolated vertices, rejecting the instance if any belongs to $Z$.
Before processing $G_t$, we introduce all vertices other than $s$
whose active intervals start at $t$, and afterwards forget all
vertices other than $s$ whose active intervals end at $t$.
A \emph{configuration} of the current bag assigns to each vertex $u$
in the bag a pair $(a_u,\sigma_u)$, where $a_u\in\{0,1\}$ indicates
whether $u$ belongs to the waiting assignment and
$\sigma_u\in\{\mathsf{U},\mathsf{P},\mathsf{W},\mathsf{M}\}$
is its \emph{reachability state}.
The states are defined as follows:
$\mathsf{U}$ (unreached) means that $u$ has never been reached;
$\mathsf{P}$ (past) that $u$ has been reached but is not currently
reachable; $\mathsf{W}$ (wait) that $u$ is currently reachable after
a wait but not after a move; and $\mathsf{M}$ (move) that $u$ is
currently reachable after a move.
State $\mathsf{M}$ takes precedence over $\mathsf{W}$, since every
continuation possible after a wait is also possible after a move.
Moreover, state $\mathsf{W}$ requires $a_u=1$, leaving seven possible
pairs per vertex and thus at most $7^{\omega+1}$ configurations per bag.
For each configuration, we store the minimum cost of a partial
assignment realizing it and reaching all previously forgotten targets.
Initially, the bag contains only $s$, and we initialize two
configurations with $\sigma_s=\mathsf{M}$, one with $a_s=0$ and cost zero
and one with $a_s=1$ and cost one.

\noindent\emph{Introduce a vertex.}
For each configuration, we branch into two configurations with
$a_u=0$ and $a_u=1$, increasing the cost by one in the latter case.
Every vertex other than $s$ is introduced in state $\mathsf{U}$.

\noindent\emph{Process a snapshot.}
We update the reachability states of all stored
vertices using their states before processing $G_t$.
We set $\sigma'_u=\mathsf{M}$ if there exists a vertex $v$ with
$\{u,v\}\in E_t$ and $\sigma_v\in\{\mathsf{W},\mathsf{M}\}$.
Otherwise, we set $\sigma'_u=\mathsf{W}$ if $a_u=1$ and
$\sigma_u=\mathsf{M}$, $\sigma'_u=\mathsf{P}$ if
$\sigma_u\neq\mathsf{U}$, and $\sigma'_u=\mathsf{U}$ otherwise.

\noindent\emph{Forget a vertex.}
We discard configurations with $u\in Z$ and
$\sigma_u=\mathsf{U}$.
In all remaining configurations, we remove the pair $(a_u,\sigma_u)$.
Whenever configurations become identical after any operation,
we retain only the one with minimum cost.

\noindent\emph{Correctness.}
By induction over the processed snapshots, the state updates correctly
capture reachability under each partial assignment.
Since forgotten vertices have no future incident edge appearances,
extending two partial assignments realizing the same configuration
by the same waiting decisions yields identical subsequent configurations.
It therefore suffices to retain only a partial assignment of minimum
cost per configuration.
The minimum final cost equals $\OPT$, and an optimal assignment
can be recovered by storing predecessors.

\noindent\emph{Running time.}
Each of the $O(n)$ introduce and forget operations takes
$O(7^{\omega+1})$ time.
Processing $G_t$ takes $O(7^{\omega+1}(|F_t|+|E_t|+1))$ time
by scanning all the stored vertices and edges once per configuration.
The total running time is thus
$O(7^\omega(n+(\omega+1)L+M))=O(8^\omega(n+L+M))$.
\end{proof}

\newcommand{\msoDerivation}{%
\conference{Throughout this section}\journal{In the following}, let $(\tg,s,Z)$
be a \WTA{} instance, where
$\deftg$ has snapshots $G_t=(V,E_t)$ for $t\in[L]$
with $G$ the footprint of $\tg$. We assume w.l.o.g. that
$G$ is connected: if any target in $Z$ lies outside
the component containing $s$, the instance is infeasible. Otherwise,
we may discard all other components without increasing any of the
parameters considered below.
The \emph{maximum temporal total degree} $\Delta^t$ of \tg{} is the
maximum number of temporal edges incident with any single vertex,
i.e., $\Delta^t\coloneq\max_{u\in V}\sum_{t\in[L]}\deg_{G_t}(u)$
where $\deg_{G_t}(u)$ denotes the degree of $u$ in $G_t$.

\conference{\treeDecompositionDefinition
\treewidthDefinition

\timDecompositionDefinition}

\conference{\smallpar{Temporal MSO Logic}}
We use the temporal monadic second-order logic (MSO) framework of
D\"oring et al.~\cite{DoringELS26}, which allows quantification over
(sets of) vertices, edges, and temporal edges.
Their framework provides different encodings of temporal graphs
as relational structures, each suited to different structural
parameters.
The \emph{Gaifman graph} of a relational structure has its elements
as vertices, with two distinct vertices adjacent if they occur
together in a tuple of any relation.
D\"oring et al.~\cite{DoringELS26} establish bounds on the treewidth of
the Gaifman graphs of their encodings in terms of the respective
structural parameters.
Together with the optimization variant of Courcelle's
theorem~\cite{Courcelle90,ArnborgLS91}, this yields FPT algorithms for problems
expressible by constant-length MSO formulas over these encodings.
We use the directed variants of the treewidth plus lifetime, 
treewidth plus maximum temporal degree,
and TIM
encodings, interpreting each temporal edge $(\{u,v\},t)$ as two
directed temporal edges $(uv,t)$ and $(vu,t)$.
As mentioned by D\"oring et al.~\cite{DoringELS26}, 
this preserves the lifetime, footprint treewidth, and TIM width,
and doubles the maximum temporal total degree.
Let $\overrightarrow{\mathcal E}$ denote the set of directed
temporal edges of \tg{}.
For directed temporal edges $e_1=(u_1v_1,t_1)$ and
$e_2=(u_2v_2,t_2)$ in $\overrightarrow{\mathcal E}$ and a vertex
$u\in V$, we use the following predicates:
\begin{itemize}
    \item $\mathsf{tail}(e_1,u)$ and $\mathsf{head}(e_1,u)$ are true
        exactly if $u=u_1$ and $u=v_1$, respectively.
    \item $\varphi_i(e_1,e_2)$, for $i\in\{1,2\}$, are true exactly if
        $\{u_1,v_1\}\cap\{u_2,v_2\}\neq\emptyset$ and
        $t_1+i=t_2$.
    \item $\mathsf{first}(e_1)$ and $\mathsf{second}(e_1)$ are true exactly
        if $t_1=1$ and $t_1=2$, respectively.
\end{itemize}
These predicates are either taken directly from D\"oring et al.
or are minor reformulations thereof, with one technical detail
concerning the encoding for treewidth plus temporal total degree.
This encoding contains the predicate $\mathsf{psuc}(e_1,e_2)$
of D\"oring et al.~\cite{DoringELS26}, which is true exactly if $e_1$ and $e_2$
share an endpoint and $t_1<t_2$.
We obtain $\varphi_i$ by restricting this relation to pairs of
temporal edges satisfying $t_1+i=t_2$.
Adding restrictions of existing relations leaves the Gaifman graph
unchanged by definition~\cite{DoringELS26}.

For a waiting assignment $A$ and directed temporal edges
$e_1,e_2\in\overrightarrow{\mathcal E}$, we define
\begin{align*}
    \varphi_{\mathrm{psuc}}(e_1,e_2,A)\coloneq
    \exists u\in V\bigl(&\mathsf{head}(e_1,u)
    \land\mathsf{tail}(e_2,u)\\
    &{}\land(\varphi_1(e_1,e_2)\lor
    (\varphi_2(e_1,e_2)\land u\in A))\bigr).
\end{align*}
This formula expresses that $e_2$ can be traversed immediately after
$e_1$ or after a single wait permitted by $A$.
Similarly, the formula
\[
    \varphi_{\mathrm{init}}(e_1,A,s)\coloneq
    \mathsf{tail}(e_1,s)\land
    (\mathsf{first}(e_1)\lor(\mathsf{second}(e_1)\land s\in A)).
\]
expresses that $e_1$ can be the first temporal edge traversed
by an $A$-admissible temporal walk from $s$.
We express the feasibility of a waiting assignment $A$ by requiring
a set $P$ of directed temporal edges such that every temporal edge
in $P$ can either be traversed first or after another temporal edge
in $P$ under $A$, and every target other than $s$ is the head of
some temporal edge in $P$. 
\begin{align}
    \varphi_{\mathrm{WTA}}(A,s,Z)\coloneq{}&
    s\in V\land Z\subseteq V\land A\subseteq V
    \nonumber\\
    {}\land{}&
    \exists P\subseteq\overrightarrow{\mathcal E}\bigl(
    (\forall e_2\in P:
    \varphi_{\mathrm{init}}(e_2,A,s)\lor
    (\exists e_1\in P:\varphi_{\mathrm{psuc}}(e_1,e_2,A)))
    \nonumber\\
    &\quad{}\land
    (\forall z\in Z\setminus\{s\}:
    \exists e_2\in P:\mathsf{head}(e_2,z))\bigr).
    \label{eq:mso-wta}
\end{align}
The first line specifies the domains of the input variables,
the second line ensures that every temporal edge in $P$ lies on
an $A$-admissible temporal walk from $s$, and the third line checks
that every target other than $s$ is the head of a temporal edge
in $P$.
Since every predecessor has a strictly smaller appearance time,
following predecessors must eventually lead to an initial temporal
edge, yielding an admissible walk from the source.
Thus, \WTA{} is equivalent to minimizing $|A|$ subject to
Equation~\eqref{eq:mso-wta}.
The following theorem then follows directly.%
}
\conference{The following additional parameterized results are presented in
Appendix~\ref{app:mso}.}
\journal{\smallpar{Parameterized Results via Meta-Theorems}
\msoDerivation}
\begin{restatable}{theorem}{logicalTheorem}\label{thm:logical}
Given a \WTA{} instance $(\tg,s,Z)$ with arbitrary target set $Z$,
an optimal waiting assignment can be computed in FPT time parameterized by
any of the following:
\begin{enumerate}
    \item the treewidth of the footprint plus the lifetime;
    \item the treewidth of the footprint plus the maximum temporal
        total degree;
    \item the width of a supplied tree-interval-membership decomposition of \tg{}.
\end{enumerate}
\end{restatable}
\newcommand{\logicalTheoremProof}{%
\begin{proof}
Equation~\eqref{eq:mso-wta} expresses the feasibility of a waiting
assignment by a constant-length MSO formula over all three
considered encodings. For the TIM encoding, we use the supplied
decomposition $(T,(B_i)_{i\in V(T)},\tau)$ of \tg{}.
The claimed FPT results follow from the temporal MSO
framework~\cite{DoringELS26} and the optimization variant of
Courcelle's theorem~\cite{ArnborgLS91}.
\end{proof}%
}
\journal{\logicalTheoremProof}

\smallpar{Acknowledgements}
ChatGPT-6 was used during the preparation
of this manuscript for the following tasks:
generating TikZ code,
minor language and grammar edits,
double-checking proofs,
and identifying additional related work.
The authors take full responsibility for all content.
\bibliography{main}

\begin{thebibliography}{10}

\bibitem{AkridaMSR21}
Eleni~C. Akrida, George~B. Mertzios, Paul~G. Spirakis, and Christoforos
  Raptopoulos.
\newblock The temporal explorer who returns to the base.
\newblock {\em Journal of Computer and System Sciences}, 120:179--193, 2021.
\newblock \href {https://doi.org/10.1016/j.jcss.2021.04.001}
  {\path{doi:10.1016/j.jcss.2021.04.001}}.

\bibitem{AlimontiK00}
Paola Alimonti and Viggo Kann.
\newblock Some {APX}-completeness results for cubic graphs.
\newblock {\em Theoretical Computer Science}, 237(1--2):123--134, 2000.
\newblock \href {https://doi.org/10.1016/S0304-3975(98)00158-3}
  {\path{doi:10.1016/S0304-3975(98)00158-3}}.

\bibitem{ArnborgLS91}
Stefan Arnborg, Jens Lagergren, and Detlef Seese.
\newblock Easy problems for tree-decomposable graphs.
\newblock {\em Journal of Algorithms}, 12(2):308--340, 1991.
\newblock \href {https://doi.org/10.1016/0196-6774(91)90006-K}
  {\path{doi:10.1016/0196-6774(91)90006-K}}.

\bibitem{BentertHNN20}
Matthias Bentert, Anne-Sophie Himmel, Andr{\'{e}} Nichterlein, and Rolf
  Niedermeier.
\newblock Efficient computation of optimal temporal walks under waiting-time
  constraints.
\newblock {\em Applied Network Science}, 5(1):73, 2020.
\newblock \href {https://doi.org/10.1007/s41109-020-00311-0}
  {\path{doi:10.1007/s41109-020-00311-0}}.

\bibitem{BodlaenderZ19}
Hans~L. Bodlaender and Tom~C. van~der Zanden.
\newblock On exploring always-connected temporal graphs of small pathwidth.
\newblock {\em Information Processing Letters}, 142:68--71, 2019.
\newblock \href {https://doi.org/10.1016/j.ipl.2018.10.016}
  {\path{doi:10.1016/j.ipl.2018.10.016}}.

\bibitem{BrunelliV23}
Filippo Brunelli and Laurent Viennot.
\newblock Computing temporal reachability under waiting-time constraints in
  linear time.
\newblock In {\em Proceedings of the 2nd Symposium on Algorithmic Foundations
  of Dynamic Networks (SAND)}, volume 257 of {\em Leibniz International
  Proceedings in Informatics (LIPIcs)}, pages 4:1--4:11, 2023.
\newblock \href {https://doi.org/10.4230/LIPIcs.SAND.2023.4}
  {\path{doi:10.4230/LIPIcs.SAND.2023.4}}.

\bibitem{BumpusM23}
Benjamin~Merlin Bumpus and Kitty Meeks.
\newblock Edge exploration of temporal graphs.
\newblock {\em Algorithmica}, 85(3):688--716, 2023.
\newblock \href {https://doi.org/10.1007/s00453-022-01018-7}
  {\path{doi:10.1007/s00453-022-01018-7}}.

\bibitem{CarrDKM00}
Robert~D. Carr, Srinivas Doddi, Goran Konjevod, and Madhav~V. Marathe.
\newblock On the red-blue set cover problem.
\newblock In {\em Proceedings of the 11th Annual ACM-SIAM Symposium on Discrete
  Algorithms (SODA)}, pages 345--353, 2000.
\newblock \href {https://doi.org/10.5555/338219.338271}
  {\path{doi:10.5555/338219.338271}}.

\bibitem{CasteigtsFQS12}
Arnaud Casteigts, Paola Flocchini, Walter Quattrociocchi, and Nicola Santoro.
\newblock Time-varying graphs and dynamic networks.
\newblock {\em International Journal of Parallel, Emergent and Distributed
  Systems}, 27(5):387--408, 2012.
\newblock \href {https://doi.org/10.1080/17445760.2012.668546}
  {\path{doi:10.1080/17445760.2012.668546}}.

\bibitem{CasteigtsHMZ21}
Arnaud Casteigts, Anne-Sophie Himmel, Hendrik Molter, and Philipp Zschoche.
\newblock Finding temporal paths under waiting time constraints.
\newblock {\em Algorithmica}, 83(9):2754--2802, 2021.
\newblock \href {https://doi.org/10.1007/s00453-021-00831-w}
  {\path{doi:10.1007/s00453-021-00831-w}}.

\bibitem{CasteigtsPS21}
Arnaud Casteigts, Joseph~G. Peters, and Jason Schoeters.
\newblock Temporal cliques admit sparse spanners.
\newblock {\em Journal of Computer and System Sciences}, 121:1--17, 2021.
\newblock \href {https://doi.org/10.1016/j.jcss.2021.04.004}
  {\path{doi:10.1016/j.jcss.2021.04.004}}.

\bibitem{CasteigtsRRZ24}
Arnaud Casteigts, Michael Raskin, Malte Renken, and Viktor Zamaraev.
\newblock Sharp thresholds in random simple temporal graphs.
\newblock {\em SIAM Journal on Computing}, 53(2):346--388, 2024.
\newblock \href {https://doi.org/10.1137/22M1511916}
  {\path{doi:10.1137/22M1511916}}.

\bibitem{ChlamtacMV23}
Eden Chlamt{\'{a}}{\v{c}}, Yury Makarychev, and Ali Vakilian.
\newblock Approximating red-blue set cover and minimum monotone satisfying
  assignment.
\newblock In {\em Proceedings of the 26th International Conference on
  Approximation Algorithms for Combinatorial Optimization Problems and 27th
  International Conference on Randomization and Computation (APPROX/RANDOM)},
  volume 275 of {\em Leibniz International Proceedings in Informatics
  (LIPIcs)}, pages 11:1--11:19, 2023.
\newblock \href {https://doi.org/10.4230/LIPIcs.APPROX/RANDOM.2023.11}
  {\path{doi:10.4230/LIPIcs.APPROX/RANDOM.2023.11}}.

\bibitem{ChristodoulouCMST26}
Filippos Christodoulou, Pierluigi Crescenzi, Andrea Marino, Ana Silva, and
  Dimitrios~M. Thilikos.
\newblock Making the interval membership width of temporal graphs connected and
  bidirectional.
\newblock {\em Journal of Computer and System Sciences}, 155:103684, 2026.
\newblock \href {https://doi.org/10.1016/j.jcss.2025.103684}
  {\path{doi:10.1016/j.jcss.2025.103684}}.

\bibitem{Chvatal79}
Va{\v{s}}ek Chv{\'{a}}tal.
\newblock A greedy heuristic for the set-covering problem.
\newblock {\em Mathematics of Operations Research}, 4(3):233--235, 1979.
\newblock \href {https://doi.org/10.1287/moor.4.3.233}
  {\path{doi:10.1287/moor.4.3.233}}.

\bibitem{Courcelle90}
Bruno Courcelle.
\newblock The monadic second-order logic of graphs. {I}. {R}ecognizable sets of
  finite graphs.
\newblock {\em Information and Computation}, 85(1):12--75, 1990.
\newblock \href {https://doi.org/10.1016/0890-5401(90)90043-H}
  {\path{doi:10.1016/0890-5401(90)90043-H}}.

\bibitem{CyganFKLMPPS15}
Marek Cygan, Fedor~V. Fomin, {\L}ukasz Kowalik, Daniel Lokshtanov, D{\'{a}}niel
  Marx, Marcin Pilipczuk, Micha{\l} Pilipczuk, and Saket Saurabh.
\newblock {\em Parameterized Algorithms}.
\newblock Springer, 2015.
\newblock \href {https://doi.org/10.1007/978-3-319-21275-3}
  {\path{doi:10.1007/978-3-319-21275-3}}.

\bibitem{DinurS04}
Irit Dinur and Shmuel Safra.
\newblock On the hardness of approximating label-cover.
\newblock {\em Information Processing Letters}, 89(5):247--254, 2004.
\newblock \href {https://doi.org/10.1016/j.ipl.2003.11.007}
  {\path{doi:10.1016/j.ipl.2003.11.007}}.

\bibitem{DinurS14}
Irit Dinur and David Steurer.
\newblock Analytical approach to parallel repetition.
\newblock In {\em Proceedings of the 46th Annual ACM Symposium on Theory of
  Computing (STOC)}, pages 624--633, 2014.
\newblock \href {https://doi.org/10.1145/2591796.2591884}
  {\path{doi:10.1145/2591796.2591884}}.

\bibitem{DoringELS26}
Michelle D{\"{o}}ring, Jessica Enright, Laura Larios-Jones, and George Skretas.
\newblock {FO} and {MSO} model checking on temporal graphs.
\newblock In {\em Proceedings of the 5th Symposium on Algorithmic Foundations
  of Dynamic Networks (SAND)}, volume 373 of {\em Leibniz International
  Proceedings in Informatics (LIPIcs)}, pages 9:1--9:17, 2026.
\newblock See \url{https://arxiv.org/abs/2602.14592} for the extended version.
\newblock \href {https://doi.org/10.4230/LIPIcs.SAND.2026.9}
  {\path{doi:10.4230/LIPIcs.SAND.2026.9}}.

\bibitem{EnrightHLM24}
Jessica Enright, Samuel~D. Hand, Laura Larios-Jones, and Kitty Meeks.
\newblock Structural parameters for dense temporal graphs.
\newblock In {\em Proceedings of the 49th International Symposium on
  Mathematical Foundations of Computer Science (MFCS)}, volume 306 of {\em
  Leibniz International Proceedings in Informatics (LIPIcs)}, pages
  52:1--52:15, 2024.
\newblock \href {https://doi.org/10.4230/LIPIcs.MFCS.2024.52}
  {\path{doi:10.4230/LIPIcs.MFCS.2024.52}}.

\bibitem{EnrightHLM26}
Jessica Enright, Samuel~D. Hand, Laura Larios-Jones, and Kitty Meeks.
\newblock Families of tractable problems with respect to
  vertex-interval-membership width and its generalisations.
\newblock In {\em Proceedings of the 5th Symposium on Algorithmic Foundations
  of Dynamic Networks (SAND)}, volume 373 of {\em Leibniz International
  Proceedings in Informatics (LIPIcs)}, pages 4:1--4:17, 2026.
\newblock \href {https://doi.org/10.4230/LIPIcs.SAND.2026.4}
  {\path{doi:10.4230/LIPIcs.SAND.2026.4}}.

\bibitem{EnrightMS21}
Jessica Enright, Kitty Meeks, and Fiona Skerman.
\newblock Assigning times to minimise reachability in temporal graphs.
\newblock {\em Journal of Computer and System Sciences}, 115:169--186, 2021.
\newblock \href {https://doi.org/10.1016/j.jcss.2020.08.001}
  {\path{doi:10.1016/j.jcss.2020.08.001}}.

\bibitem{KuritaMSU25}
Kazuhiro Kurita, Andrea Marino, Jason Schoeters, and Takeaki Uno.
\newblock Spanner enumeration for temporal graphs.
\newblock In {\em Proceedings of the 4th Symposium on Algorithmic Foundations
  of Dynamic Networks (SAND)}, volume 330 of {\em Leibniz International
  Proceedings in Informatics (LIPIcs)}, pages 9:1--9:21, 2025.
\newblock \href {https://doi.org/10.4230/LIPIcs.SAND.2025.9}
  {\path{doi:10.4230/LIPIcs.SAND.2025.9}}.

\bibitem{KutnerS25}
David~C. Kutner and Anouk Sommer.
\newblock Better late, then? {T}he hardness of choosing delays to meet
  passenger demands in temporal graphs.
\newblock In {\em Proceedings of the 4th Symposium on Algorithmic Foundations
  of Dynamic Networks (SAND)}, volume 330 of {\em Leibniz International
  Proceedings in Informatics (LIPIcs)}, pages 7:1--7:18, 2025.
\newblock \href {https://doi.org/10.4230/LIPIcs.SAND.2025.7}
  {\path{doi:10.4230/LIPIcs.SAND.2025.7}}.

\bibitem{MeuselMMR26}
Julia Meusel, Nils Morawietz, Matthias M{\"{u}}ller-Hannemann, and Klaus
  Reinhardt.
\newblock Minimize the sum of waiting times in periodic temporal trees.
\newblock In {\em Proceedings of the 5th Symposium on Algorithmic Foundations
  of Dynamic Networks (SAND)}, volume 373 of {\em Leibniz International
  Proceedings in Informatics (LIPIcs)}, pages 19:1--19:14, 2026.
\newblock \href {https://doi.org/10.4230/LIPIcs.SAND.2026.19}
  {\path{doi:10.4230/LIPIcs.SAND.2026.19}}.

\bibitem{Michail16}
Othon Michail.
\newblock An introduction to temporal graphs: An algorithmic perspective.
\newblock {\em Internet Mathematics}, 12(4):239--280, 2016.
\newblock \href {https://doi.org/10.1080/15427951.2016.1177801}
  {\path{doi:10.1080/15427951.2016.1177801}}.

\bibitem{ThejaswiLG25}
Suhas Thejaswi, Juho Lauri, and Aristides Gionis.
\newblock Restless reachability problems in temporal graphs.
\newblock {\em Knowledge and Information Systems}, 67(7):5651--5697, 2025.
\newblock \href {https://doi.org/10.1007/s10115-025-02405-6}
  {\path{doi:10.1007/s10115-025-02405-6}}.

\end{thebibliography}

\conference{%
\appendix

\section{Reachability Under a Fixed Waiting Assignment}
\label{app:assignment-verification}

\assignmentVerification*
\assignmentVerificationProof

\section{Additional Hardness Proofs}
\label{app:hardness}

\subsection{Single-Target Hardness}
\label{app:hardness-single-target}

\singleTargetHardness*
\singleTargetHardnessProof

\subsection{Hardness on Stars and Radius-Two Trees}
\label{app:hardness-trees}

\treeHardness*
\treeHardnessProof

\subsection{Temporal Modular-Width and Cliquewidth}
\label{app:hardness-width}

\modularWidthHardness*
\modularWidthHardnessProof

\section{Parameterized Results via Meta-Theorems}
\label{app:mso}
\msoDerivation

\logicalTheorem*
\logicalTheoremProof%
}
\end{document}